\documentclass{article}

\usepackage[main, final]{neurips_2026}

\usepackage[utf8]{inputenc}
\usepackage[T1]{fontenc}
\usepackage{hyperref}
\usepackage{url}
\usepackage{booktabs}
\usepackage{amsfonts}
\usepackage{amsmath}
\usepackage{amssymb}
\usepackage{amsthm}
\usepackage{nicefrac}
\usepackage{microtype}
\usepackage[table]{xcolor}
\usepackage{graphicx}
\usepackage{multirow}
\usepackage{algorithm}
\usepackage{algpseudocode}
\usepackage{subcaption}
\usepackage{wrapfig}
\usepackage{tikz}
\usetikzlibrary{positioning,arrows.meta,shapes,calc,backgrounds,fit}
\usepackage{pifont}

\hypersetup{
    colorlinks=true,
    linkcolor=blue!60!black,
    citecolor=blue!60!black,
    urlcolor=blue!60!black,
}

\newtheorem{theorem}{Theorem}
\newtheorem{proposition}{Proposition}
\newtheorem{lemma}{Lemma}
\theoremstyle{definition}

\theoremstyle{remark}
\newtheorem{remark}{Remark}

\newcommand{\gpa}{\textsc{GPA}\xspace}

\newcommand{\drakes}{\textsc{DRAKES}\xspace}
\newcommand{\ctrldna}{\textsc{Ctrl-DNA}\xspace}
\newcommand{\evo}{\textsc{Evo 2}\xspace}
\newcommand{\cmark}{\textcolor{green!55!black}{\ding{51}}}
\newcommand{\xmark}{\textcolor{red!70!black}{\ding{55}}}
\newcommand{\pmark}{\textcolor{orange!80!black}{$\sim$}}
\newcommand{\svdd}{\textsc{SVDD}\xspace}
\newcommand{\ism}{\textsc{ISM}\xspace}
\newcommand{\ledidi}{\textsc{LEDIDI}\xspace}
\newcommand{\dnacraft}{\textsc{DNA-CRAFT}\xspace}
\newcommand{\smcamot}{\textsc{SMC}\textsubscript{amot}\xspace}
\newcommand{\sgdd}{\textsc{SGDD}\xspace}

\newcommand{\KL}{\operatorname{KL}}
\newcommand{\ESS}{\operatorname{ESS}}
\usepackage{xspace}

\title{GPA: Generative Population Annealing for Test-Time Sequence Design with Pretrained Generative Models}

\author{%
  Anirban Sarkar, Alejandra Duran \& Peter Koo \\
  Quantitative Biology \\
  Cold Spring Harbor Laboratory \\
  NY, USA \\
  \texttt{\{asarkar, duran, koo\}@cshl.edu}
}

\begin{document}
\maketitle

\begin{abstract}
Oracle-guided biological sequence design must improve predicted function without moving outside the sequence distribution where the oracle is trustworthy. We introduce Generative Population Annealing (\gpa), a test-time sampler for sequence design with a frozen generator and frozen oracle. \gpa{} uses established annealed sequential Monte Carlo machinery in an outer loop over completed sequences. Effective sample size determines the reward increment, after which sequences are reweighted, systematically resampled, and mutated through a model-specific operation supplied by the frozen generator. The terminal population is retained for downstream selection. A reward-tilted prior provides the theoretical reference; practical variants modify the proposal or objective to trade activity, specificity, fidelity, and diversity. Across enhancer and promoter benchmarks, \gpa{} scales to thousands of sequences and is competitive with inference-time samplers, gradient-based editors, tree-search diffusion, and reward-fine-tuned generators. The same inference loop is evaluated with masked discrete-diffusion and autoregressive DNA generators. Within a fixed inference configuration, varying the terminal reward temperature produces different activity--fidelity operating points without reward-specific generator fine-tuning. We characterize this trade-off together with the contributions of population search and downstream selection. Specialized baselines retain higher raw activity, accessibility, or diversity at their own operating points. Cross-oracle evaluation tests transfer to a held-out predictor, and a sequence-level audit finds shorter homopolymer runs than \ctrldna{} in the HepG2 design pools (5.1 bp mean maximum run versus 20.9 bp). All validation remains computational.
\end{abstract}

\section{Introduction}\label{sec:intro}

Designing biological sequences with specified functions is a central problem in synthetic biology. We focus on cell-type-specific regulatory DNA, enhancers and promoters, where the goal is to design sequences that drive activity in a chosen cellular context while remaining biologically plausible. This is a useful testbed for oracle-guided design because the sequence-to-function map is high-dimensional, combinatorial, and only partially observed. Regulatory activity depends on transcription-factor motifs, local sequence context, and chromatin state, so computational methods typically rely on an oracle: a sequence-to-function model trained on experimental measurements and used to score, guide, or reward candidate sequences during search \citep{de2025modelling}. Existing approaches include \textit{in silico} evolution \citep{vaishnav2022evolution,taskiran2024cell}, gradient-based editing \citep{linder2021fast,schreiber2025programmatic}, genetic algorithms \citep{li2025modeling}, conditional generation \citep{avdeyev2023dirichlet,stark2024dirichlet,sarkar2024designing,dasilva2026designing,awasthi2026conditional}, reward-specific fine-tuning of generative priors \citep{drakes2024,ctrldna2025}, and reward-tilted sampling \citep{lee2025debiasing,paniouli2025,skreta2025fk}. Across these methods, the central challenge is that aggressive optimization can move designs away from the oracle's training distribution, where predicted activity becomes unreliable. A useful design sampler must therefore balance oracle-directed improvement against a prior over natural sequences, while returning a sufficiently diverse population of candidates for downstream experimental screening.

\textbf{Oracle optimization and reward hacking.}
A direct approach is to start from a sequence, evaluate the oracle, and iteratively edit the sequence toward higher predicted activity. Because the oracle is a learned model trained on a finite experimental dataset, sequences that maximize its prediction can exploit model-specific artifacts instead of regulatory logic that transfers beyond the training oracle. In regulatory DNA this appears as excessive motif tiling, low-complexity patterns, or designs that score highly under the optimization oracle but fail under held-out models or plausibility checks. This failure mode is not specific to regulatory genomics. It reflects a broader problem in reward-driven generation, where optimizing a learned proxy can move samples outside the region in which the proxy is reliable \citep{skalse2022defining,clark2024draft,gao2023scalinglawsoverop}. A pretrained generator provides a reference distribution learned from sequence data. Combining this prior with an oracle can constrain search, although high model likelihood does not guarantee reliable activity predictions or experimental function.

\textbf{Fine-tuning generative priors.}
One approach updates a pretrained generator against the reward while regularizing toward the original model, using direct differentiation or reinforcement learning \citep{drakes2024,ouyang2022rlhf}. Recent biological sequence design methods instantiate this strategy with different backbones and optimization schemes. \drakes{} \citep{drakes2024} backpropagates a Gumbel-softmax-relaxed reward through the denoising trajectory of a pretrained masked-diffusion model, while \ctrldna{} \citep{ctrldna2025} applies constrained proximal policy optimization (PPO) to a HyenaDNA backbone with explicit specificity constraints. These methods can produce high-activity designs, but each new oracle, cell type, or constraint requires another optimization run. The generator is also updated directly against the oracle reward. When that update is strong, the resulting distribution can lose diversity or drift toward degenerate sequence patterns, weakening the prior constraint that motivated the pretrained generator in the first place.

\textbf{Frozen-prior test-time sampling.}
A second approach keeps the generator fixed and changes sampling at inference time. Twisted Diffusion Sampler, reward-guided SMC, and Feynman--Kac correctors already provide mechanisms for controlling pretrained diffusion models without updating their parameters \citep{tds2023,lee2025debiasing,paniouli2025,skreta2025fk,skreta2026discretefk}. These methods differ in their intermediate distributions, proposal constructions, and resampling procedures. \dnacraft{} combines a separately trained class-conditioned diffusion model with Monte Carlo tree guidance for regulatory-DNA design \citep{awasthi2026conditional}. In this work, we study an outer annealed-SMC procedure over completed sequences, using the frozen generator to propose mutations between successive sequence populations. We evaluate how this construction behaves across generator classes, population sizes, and design objectives.

We present \gpa{}, a biological sequence-design procedure that instantiates established annealed-SMC machinery with frozen generative models. The outer algorithm operates on completed sequences and separates reward annealing and population resampling from generator-specific mutation operations. At each iteration, effective sample size (ESS) determines the reward increment, the population is reweighted and systematically resampled, and the generator proposes sequence mutations. We evaluate the resulting populations and the subsets selected from them for downstream screening. Our contributions are:
\begin{itemize}
\item We implement a common outer particle procedure with model-specific mutation operations and evaluate it with masked discrete-diffusion and autoregressive DNA generators.
\item We characterize population-scale sequence design across enhancer and promoter tasks, including activity--specificity--fidelity trade-offs and the contributions of individual controls and post-hoc selection.
\item We assess transfer to a held-out oracle and test for specific sequence pathologies, alongside comparisons with inference-time steering, sequence editing, tree search, and reward-specific generator fine-tuning.
\end{itemize}

Each implementation supplies an initial population, a generator-specific mutation operation, and a sequence-level reward. Changing the generator requires a suitable mutation operation, while the outer annealing and resampling procedure remains unchanged.


\section{Background}\label{sec:bg}

\paragraph{Pretrained generative models over biological sequences.}
Let $\Sigma$ denote a discrete vocabulary, such as $\{A,C,G,T\}$ for DNA or the amino-acid alphabet for proteins, and let $\mathcal{X}=\Sigma^L$ be the space of length-$L$ sequences. A pretrained generative model defines a prior distribution $p_\theta$ over $\mathcal{X}$, assigning higher probability to sequences that resemble its training corpus. In biological sequence design, this prior is useful because useful designs occupy a small and structured subset of an exponentially large discrete space, while purely reward-driven search can move rapidly into regions with little support under the biological training distribution.

Different model classes provide different ways to sample or locally perturb sequences. Discrete diffusion models define a corruption process and learn the reverse denoising distribution, enabling partial corruption followed by resampling of masked positions \citep{austin2021d3pm,lou2024sedd,sahoo2024mdlm}. Autoregressive models factorize $p_\theta(x)=\prod_t p_\theta(x_t\mid x_{<t})$ and can resample tokens under a partial context \citep{hyenadna2023,evo2024}. Continuous diffusion models operate through relaxed sequence representations and require an additional discretization or decoding step before returning discrete sequences. In this work, we treat the generator through the operation required by \gpa{}: a model-defined mutation kernel that proposes sequence variants while keeping search anchored to the pretrained prior. The theoretical analysis in Sec.~\ref{sec:method:theory} states the standard SMC assumptions explicitly; the implementation uses generator-defined proposals to restore diversity while keeping mutations tied to the pretrained prior.

\paragraph{Design strategies built on generative models.}
Design methods differ in where task information enters the model or sampling procedure. Conditional generators are trained or fine-tuned to produce sequences for specified classes or cellular conditions \citep{sarkar2024designing,awasthi2026conditional,dasilva2026designing,avdeyev2023dirichlet,stark2024dirichlet}. Reward-specific adaptation instead updates a generator or policy against an objective. \drakes{} differentiates the reward through discrete-diffusion trajectories while regularizing toward the pretrained model \citep{drakes2024}; \ctrldna{} and TACO use reinforcement learning \citep{ctrldna2025,taco2024}. GFlowNets train policies whose terminal distributions are proportional to specified nonnegative rewards under the corresponding flow constraints, without necessarily starting from a pretrained prior \citep{jain2022gflownetbio}.

Inference-time methods keep the generator parameters fixed and alter sampling, proposal selection, or search \citep{li2024svdd,paniouli2025,skreta2026discretefk}. Related approaches use language models for directed evolution or apply SMC during language generation \citep{jiang2024rapid,lew2023llamppl,loula2025syntsmc,dang2025particlegibbs}. Reward-specific training can be amortized over later samples. Inference-time methods avoid that training but repeat search and oracle-evaluation costs for each design run. GPA belongs to this latter class. Appendix~\ref{app:method_compare}, Table~\ref{tab:method_compare} compares the relevant methods.

\paragraph{Reward-tilted sequence design.}
A design task specifies a desired property through an oracle reward $r:\mathcal{X}\to\mathbb{R}$, typically a learned sequence-to-function model trained on experimental measurements \citep{de2025modelling}. In our experiments, this reward represents enhancer or promoter activity, with multi-cell-type settings handled by combining target-cell activity with penalties for off-target activity \citep{ctrldna2025,awasthi2026conditional,drakes2024}. The same formulation can also accommodate other learned or computed sequence-level objectives, such as binding affinity or structural compatibility, provided they can be evaluated as rewards over candidate sequences \citep{proteinguide2025,geffner2025proteina,tang2024peptune}. Sampling from $p_\theta$ alone preserves the pretrained sequence distribution but does not target the desired function. Maximizing $r$ alone can exploit the oracle outside the region where its predictions are reliable \citep{skalse2022defining,gao2023scalinglawsoverop,clark2024draft}. A standard way to combine the pretrained prior and oracle reward is to sample from the reward-tilted distribution \citep{neal2001ais,delmoral2006smc,tds2023,paniouli2025}
\begin{equation}\label{eq:tilted}
    \pi_\beta(x) \propto p_\theta(x)\exp(\beta r(x)),
\end{equation}
where $\beta\geq0$ controls the strength of selection toward high-reward sequences.

For $\beta>0$, $\pi_\beta$ maximizes expected reward minus $\beta^{-1}\KL(\pi\|p_\theta)$ over distributions supported by the prior \citep{boyd2004convex}. The coefficient $\beta$ therefore controls the reward--prior trade-off. Related KL-regularized objectives are used in reward-specific generator fine-tuning \citep{ouyang2022rlhf,drakes2024}; here the distribution serves as an ideal sampling target while the generator remains fixed. Annealed importance sampling, SMC samplers, and population annealing provide established approaches for approximating such targets \citep{neal2001ais,delmoral2006smc,hukushima2003pa,machta2010pa,wang2015pa}. GPA adopts this machinery for the sequence-design procedure studied below.

\paragraph{Sequential Monte Carlo and population annealing.}
Sequential Monte Carlo (SMC) approximates a difficult target distribution through a sequence of easier intermediate targets \citep{delmoral2006smc,naesseth2019elements}. For the reward-tilted target in Eq.~\ref{eq:tilted}, this corresponds to an annealing path
\[
    \pi_{\beta_0},\pi_{\beta_1},\ldots,\pi_{\beta_T},
    \qquad
    0=\beta_0<\beta_1<\cdots<\beta_T=\beta_* .
\]
The sampler maintains a population of $N$ weighted sequences $\{(x_t^i,w_t^i)\}_{i=1}^N$. The weighted population approximates the target distribution and can be used both to estimate expectations and to obtain candidate samples \citep{doucet2009tutorial,chopin2002smc}. In our sequence-design experiments, we evaluate the terminal population and subsets selected from it for downstream screening.

At each step, weights are updated by the incremental reward tilt,
\[
    w_{t+1}^i \propto w_t^i
    \exp\{(\beta_{t+1}-\beta_t)r(x_t^i)\}.
\]
Effective sample size,
\[
    \ESS_t = \frac{(\sum_i w_t^i)^2}{\sum_i (w_t^i)^2},
\]
measures concentration of the importance weights and is commonly used to control resampling or adaptation \citep{liuchen1995,delmoral2012adaptive}. In adaptive annealed SMC, the next temperature can be chosen to maintain a prescribed ESS after incremental reweighting. GPA uses this established approach to choose $\Delta\beta$ by bisection, subject to the terminal temperature $\beta_*$. It then systematically resamples the full population, resets the weights, and applies a mutation step at every outer iteration. ESS therefore controls the temperature increment in this implementation, rather than whether resampling occurs.

Population annealing uses closely related reweighting, resampling, and mutation procedures in statistical physics \citep{hukushima2003pa,machta2010pa,wang2015pa}. The standard conditions needed for annealed-SMC convergence, and their relation to the implemented GPA mutations, are discussed in Sec.~\ref{sec:method:theory}. Appendices~\ref{app:method_compare} and~\ref{sec:related} compare related method families.

\paragraph{Inference-time steering and the position of GPA.}
Existing methods place inference-time control at different points in generation. Twisted Diffusion Sampler and debiasing-guidance methods construct particle approximations along diffusion trajectories \citep{tds2023,lee2025debiasing}. \smcamot{} uses an approximate locally optimal proposal based on a first-order reward expansion \citep{paniouli2025}, while \svdd{} uses soft-value-weighted proposal selection during denoising \citep{li2024svdd}. Feynman--Kac Correctors derives controlled dynamics for continuous diffusion \citep{skreta2025fk}; Discrete Feynman--Kac Correctors develops corresponding constructions for discrete masked diffusion, including external-reward tilting \citep{skreta2026discretefk}. These methods already support inference-time control without updating the pretrained generator.

GPA instead anneals the reward over populations of completed sequences. Its outer updates follow the reward-temperature schedule, while the generator supplies a mutation operation between completed-sequence populations. Base GPA evaluates rewards directly on these sequences without constructing a reward-to-go approximation for intermediate denoising states. This is a difference in the sampling construction, not a restriction on whether other methods can use rewards defined on completed samples. The optional DPS variant additionally differentiates through a complete relaxed sequence representation.

Clean-Sample Markov Chain also operates on completed samples and uses corruption followed by denoising to propose moves \citep{csmc2026}. It applies a Metropolis--Hastings correction, whereas GPA couples candidates through population resampling while increasing the reward tilt. Thus, neither clean-sample evaluation nor corruption--regeneration proposals are unique to GPA. Our contribution is to implement and evaluate this outer population-annealing procedure with different generator-specific mutations, thousands of candidates, and explicit assessment of both terminal populations and selected design subsets.

\section{The GPA Algorithm}\label{sec:method}

\subsection{Core algorithm}\label{sec:method:core}

\gpa{} implements an outer population-annealing procedure over completed sequences, using Eq.~\ref{eq:tilted} as its theoretical reference. Starting from an initial population, it chooses each reward increment using ESS, reweights and systematically resamples the population, and applies a generator-specific mutation. With MDLM, mutation uses partial masking followed by denoising \citep{rerd2025}; with HyenaDNA, it uses partial-context resampling; and with a Dirichlet Flow Matching generator, it uses partial re-noising and regeneration. These implementations share the outer annealing, weighting, and resampling logic but require different mutation operations. The target-preservation assumptions for these operations are discussed in Sec.~\ref{sec:method:theory}. Appendices~\ref{app:agnostic} and~\ref{app:dfm} describe the interfaces. Figure~\ref{fig:overview} summarizes the loop; Appendix~\ref{app:algorithm} gives pseudocode and Appendix~\ref{app:walkthrough} gives a worked example.

\paragraph{Population as the design output.}
We retain the terminal particles as the candidate design pool and evaluate both this population and subsets selected for downstream screening. Increasing $N$ expands the population available for search and selection at additional computational cost. 

\subsection{Practical extensions}\label{sec:method:ext}

\paragraph{Branch factor $K$.}
A practical way to increase local selection pressure is to draw $K$ proposals for each sequence and retain the one with the highest reward. This changes the proposal distribution rather than leaving the base target in Eq.~\ref{eq:tilted} unchanged. Under a symmetric proposal, this is the standard maximum order-statistic proposal, which adds a monotone reward-dependent shaping term (Appendix~\ref{app:K}). Empirically, increasing $K$ has a similar qualitative effect to increasing selection pressure, at extra oracle-evaluation cost.

\paragraph{Gumbel-softmax oracle gradient.}
For differentiable oracles, we optionally bias proposals using gradients of $r$ with respect to a relaxed sequence representation, implemented with a straight-through Gumbel-softmax estimator and strength $\eta$ \citep{maddison2017concrete,jang2017categorical}. This is a proposal heuristic, not part of the base SMC target, and is unavailable for strictly black-box or API-only oracles. The oracle is never evaluated on a masked sequence: reweighting and branch selection both score fully denoised, discrete sequences. DPS differentiates through a complete four-nucleotide representation obtained by dropping the mask channel and renormalizing the remaining channels. This relaxation can lie outside the oracle's discrete training inputs. Because the gradient-biased proposal is not corrected in the importance weights, it does not generally preserve the base tilted target. We treat DPS as a practical proposal modification and retain the non-DPS configuration as the reference for black-box rewards. The \dnacraft{} recipe optionally adds a soft GC-content penalty with target $\mathrm{gct}=0.60$ within this gradient update. This is also a proposal modification, not a guarantee of target preservation. It is ablated in Appendix~\ref{app:dnacraft_full} and omitted throughout Sec.~\ref{sec:results:smc}.

\paragraph{Diversity regularization.}
To reduce population collapse, we optionally add a population-conformity penalty $\lambda c(x;S_t)$, where $c$ is the fraction of positions matching the current population majority token. This gives the population-dependent expression
\begin{equation}
    \widetilde{\pi}_{\beta,\lambda}(x\mid S_t)
    \propto p_\theta(x)\exp\{\beta r(x)-\lambda c(x;S_t)\}.
\end{equation}
Because $S_t$ changes during sampling, this defines an interacting-particle heuristic rather than a fixed single-sequence target. The standard convergence statement in Sec.~\ref{sec:method:theory} does not establish convergence of this variant, and we report whenever $\lambda>0$.

Base \gpa{} uses $K=1$, no DPS or GC proposal shaping, and $\lambda=0$. Its relation to Eq.~\ref{eq:tilted} also depends on the initialization and mutation conditions discussed in Sec.~\ref{sec:method:theory}. In the practical configurations, branching, DPS, and GC centering modify proposals; $\mathrm{pw}$ defines a fixed sequence-level reward; and $\lambda$ introduces a population-dependent interaction. DPS requires oracle gradients, while GC centering is applied within the same gradient-based proposal update in our implementation. In the matched $\beta_*=2$ Gosai ablation, removing DPS reduces predicted activity and accessibility, whereas removing branching or $\lambda$ individually has smaller effects on the reported metrics (Appendix~\ref{app:gosai_full}). These are conditional effects within that configuration and should not be interpreted as additive contributions or assumed to hold at other temperatures.
\subsection{Multi-objective design via $\mathrm{pw}$}\label{sec:method:pw}

For multi-cell-type design, we combine target-cell activity with an off-target penalty using the linear fitness
\begin{equation}\label{eq:fitness}
    r_{\mathrm{pw}}(x) =
    r_{\mathrm{target}}(x)
    - \mathrm{pw}\cdot\frac{1}{|\mathcal{O}|}
    \sum_{c\in\mathcal{O}} r_c(x),
\end{equation}
where $\mathcal{O}$ is the set of off-target cell types and $\mathrm{pw}\geq0$ is the penalty weight. Sweeping $\mathrm{pw}$ explores the activity--specificity trade-off without re-training the generator or oracle. This is a linear scalarization of the multi-objective trade-off, with $\mathrm{pw}$ playing the role of a Lagrange multiplier; Appendix~\ref{app:lagrangian} gives the corresponding formal statement. In our sweeps on the \dnacraft{} HepG2 protocol, raising $\mathrm{pw}$ increased MinGap without a consistent decrease in motif correlation, 3-mer correlation, or diversity, with gains flattening beyond $\mathrm{pw}\approx0.30$ (Appendix~\ref{app:dnacraft_full}, Table~\ref{tab:pw_sweep}). We report this as benchmark-specific rather than a general claim that specificity is cost-free; $\mathrm{pw}$ and $\beta_*$ control different axes and both should be swept over a modest task-specific range.

\begin{figure}
    \centering
    \includegraphics[width=1\linewidth]{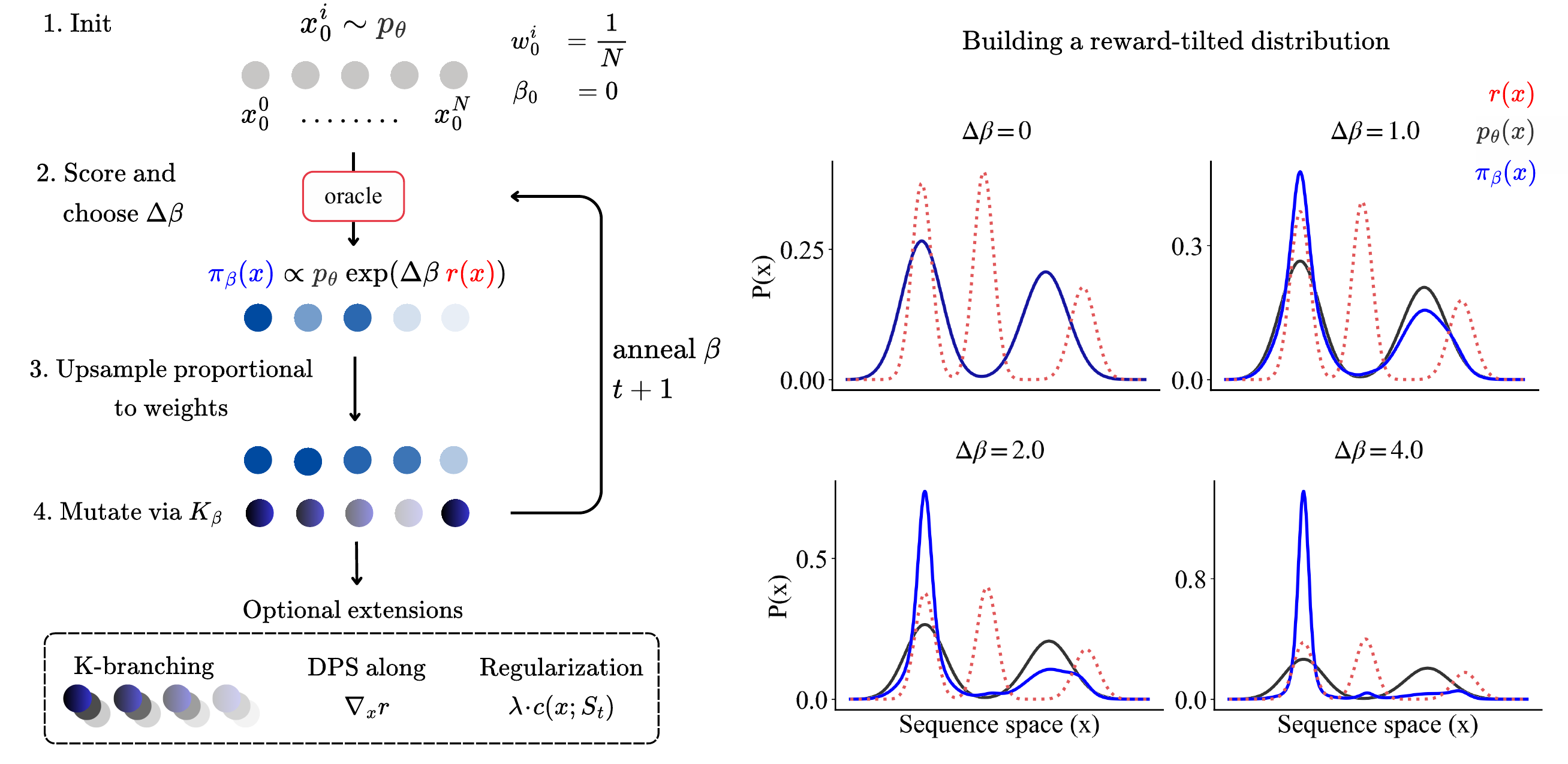}
\caption{\gpa{} overview. \textbf{Left:} Starting from an initial population, \gpa{} adapts $\beta$ by ESS, reweights and systematically resamples the population, and applies generator-specific mutations; the full final population is returned as the design pool. Optional controls shape the proposal or target. \textbf{Right:} Increasing $\beta$ shifts mass toward higher-reward regions while remaining modulated by the pretrained prior. At $\Delta\beta=0$, the tilted distribution coincides with the prior, so only one curve is visible in the first panel.}
\label{fig:overview}
\end{figure}

\subsection{Standard SMC facts used by \gpa{}}\label{sec:method:theory}

Annealed SMC provides the theoretical reference for GPA \citep{delmoral2006smc,naesseth2019elements}. Under the usual regularity conditions, including a correctly initialized particle approximation, valid importance weights, unbiased resampling, and suitable mutation kernels, estimates of target expectations converge with Monte Carlo error of order $\mathcal{O}(N^{-1/2})$. Adaptive schedules can also be analyzed under additional assumptions \citep{delmoral2012adaptive}. These are established results rather than new guarantees for the implemented GPA procedure. In particular, we do not establish that the generator-defined mutations preserve $\pi_\beta$ exactly. The practical proposal modifications and population-dependent penalty require further qualifications, as described in Sec.~\ref{sec:method:ext} and Appendix~\ref{app:theory}.

\section{Results}\label{sec:results}

We evaluate \gpa{} across four comparisons: the \dnacraft{} enhancer benchmark (\S\ref{sec:results:dnacraft}), a cross-oracle reward-inflation test (\S\ref{sec:results:ism}), the Gosai HepG2 sampler benchmark (\S\ref{sec:results:smc}), and a \ctrldna{} promoter-design comparison using HyenaDNA (\S\ref{sec:results:promoter}). Together, these comparisons ask whether population-scale frozen-prior sampling can improve predicted function while preserving prior- or benchmark-based evidence of sequence fidelity and reducing oracle-specific optimization artifacts. Ablations for population size, branch factor, DPS, GC-centering, runtime, and naturalness are in the appendix. Across benchmarks, \gpa{} runs in minutes to tens of minutes per seed on a single H100 without per-task policy optimization; on the K562 enhancer runtime comparison, it is $3.4\times$ faster than \ledidi{} and $9.3\times$ faster than \ism{} for a matched 5{,}000-sequence pool.

\subsection{Cell-type-specific enhancer design on the 3-cell benchmark}\label{sec:results:dnacraft}

\begin{table}[!b]
\caption{\textbf{\dnacraft{} enhancer benchmark.} Top-64 sequences selected by \texttt{by\_pool\_composite}, matched to \dnacraft{}'s $G^\ast$ at $N_{\max}=64$. \gpa{} values are means across 3 runs on a 5{,}000-particle pool. Baselines from \citet{awasthi2026conditional}; standard deviations in Appendix Table~\ref{tab:dnacraft_std}.}
\label{tab:dnacraft}
\centering
\footnotesize
\setlength{\tabcolsep}{3pt}
\renewcommand{\arraystretch}{1.05}
\begin{tabular*}{\linewidth}{@{\extracolsep{\fill}} l l c c c c c c c c c @{}}
\toprule
Cell & Metric & SMC & CG & TDS & DRAKES & D3 & Ledidi & Ctrl-DNA & DNA-CRAFT & \textbf{\gpa{}} \\
\midrule
\multirow{4}{*}{HepG2}
 & MinGap $\uparrow$    & 1.61 & $-$0.23 & 0.40 & $-$1.40 & 0.05 & 5.77 & \textbf{7.79} & 4.35 & 6.91 \\
 & Motif $\uparrow$     & 0.55 & 0.86 & 0.40 & 0.06 & 0.87 & 0.58 & 0.63 & \textbf{0.92} & \textbf{0.92} \\
 & 3-mer $\uparrow$     & 0.81 & 0.97 & 0.74 & $-$0.36 & \textbf{0.98} & 0.76 & 0.49 & \textbf{0.98} & 0.95 \\
 & Diversity $\uparrow$ & 0.83 & \textbf{1.98} & 0.96 & 1.86 & \textbf{1.98} & \textbf{1.98} & 1.90 & \textbf{1.98} & 1.86 \\
\midrule
\multirow{4}{*}{K562}
 & MinGap $\uparrow$    & 4.12 & 0.00 & 1.62 & $-$0.20 & 0.18 & 7.66 & \textbf{9.07} & 5.69 & 8.13 \\
 & Motif $\uparrow$     & 0.45 & 0.85 & 0.51 & 0.14 & 0.86 & 0.65 & 0.63 & 0.93 & \textbf{0.94} \\
 & 3-mer $\uparrow$     & 0.66 & 0.94 & 0.65 & $-$0.35 & 0.96 & 0.69 & 0.41 & \textbf{0.98} & 0.95 \\
 & Diversity $\uparrow$ & 0.31 & \textbf{1.98} & 0.64 & 1.96 & \textbf{1.98} & \textbf{1.98} & 1.90 & \textbf{1.98} & 1.83 \\
\midrule
\multirow{4}{*}{SK-N-SH}
 & MinGap $\uparrow$    & 0.56 & $-$0.28 & 0.19 & 0.09 & $-$0.01 & 3.03 & 3.72 & 3.23 & \textbf{4.98} \\
 & Motif $\uparrow$     & 0.52 & 0.86 & 0.48 & 0.23 & 0.84 & 0.38 & 0.48 & 0.88 & \textbf{0.92} \\
 & 3-mer $\uparrow$     & 0.78 & 0.95 & 0.72 & $-$0.38 & 0.93 & 0.37 & 0.20 & \textbf{0.97} & 0.94 \\
 & Diversity $\uparrow$ & 1.27 & \textbf{1.98} & 0.92 & 1.83 & 1.97 & \textbf{1.98} & 1.86 & \textbf{1.98} & 1.86 \\
\bottomrule
\end{tabular*}
\end{table}

We first evaluate \gpa{} on the \dnacraft{} enhancer-design benchmark. The task is to design $200$ bp regulatory sequences with high predicted activity in a target cell type while preserving motif and $k$-mer statistics of high-activity natural enhancers. The benchmark uses the Gosai MPRA dataset \citep{gosai2024mpra}, which contains approximately $798{,}000$ enhancer sequences measured in HepG2, K562, and SK-N-SH cells. We follow the \dnacraft{} protocol \citep{awasthi2026conditional}: a 50/50 graph-cluster split is used to train separate design-time and evaluation Enformer oracles, and outputs are evaluated by MinGap to a real top-99.9\% anchor, motif correlation, 3-mer correlation, and sequence diversity, measured as mean per-position Shannon entropy in bits ($\log_2 4 = 2$ is the maximum). \gpa{} runs at inference time on the publicly available MDLM backbone of \citet{sahoo2024mdlm}; \dnacraft{} reports its strongest results with DiMamba, so the backbone is not matched.

We report MinGap alongside motif and 3-mer correlations to assess predicted function and agreement with the benchmark reference separately.

For the main comparison, we use \gpa{} with $K=8$ and DPS and select 64 sequences from each 5{,}000-sequence pool using \dnacraft{}'s greedy pool-composite rule. GPA has higher MinGap than the reported \dnacraft{} results in all three cell types and matches or exceeds motif correlation, while \dnacraft{} has higher 3-mer correlation and diversity. The methods use different trained generators: GPA uses the public MDLM checkpoint, whereas \dnacraft{} uses a separately trained class-conditioned diffusion model with a DiMamba backbone. DNA-CRAFT's trained checkpoint was unavailable for a matched-generator comparison, so these results compare complete design procedures and do not isolate the search algorithm.

\gpa{} does not reach the diversity ceiling of this benchmark: several baselines report Diversity $=1.98$, while \gpa{} reaches $1.83$--$1.86$. Appendix~\ref{app:naturalness} audits the HepG2 top-128 pools and finds long homopolymer tracts in \ctrldna{} designs ($20.9$ bp mean maximum run) but not in \gpa{} ($5.1$ bp, close to the real Gosai value of $5.4$ bp).

Population size is the main budget parameter. With the recipe and top-64 rule fixed, increasing $N$ from $128$ to $20{,}000$ improves MinGap by $+1.03$ in HepG2, $+1.08$ in K562, and $+2.98$ in SK-N-SH, with gains in motif correlation, 3-mer correlation, and diversity (Appendix~\ref{app:n_sweep}). We use $N=5{,}000$ as a runtime-benefit compromise; moving to $20{,}000$ improves every metric but gives modest average gains for a $4\times$ larger pool.

\subsection{Cross-oracle evaluation of reward inflation}\label{sec:results:ism}

\begin{figure}[!b]
\centering

\begin{minipage}[c]{0.48\linewidth}
  \centering
  \includegraphics[width=\linewidth]{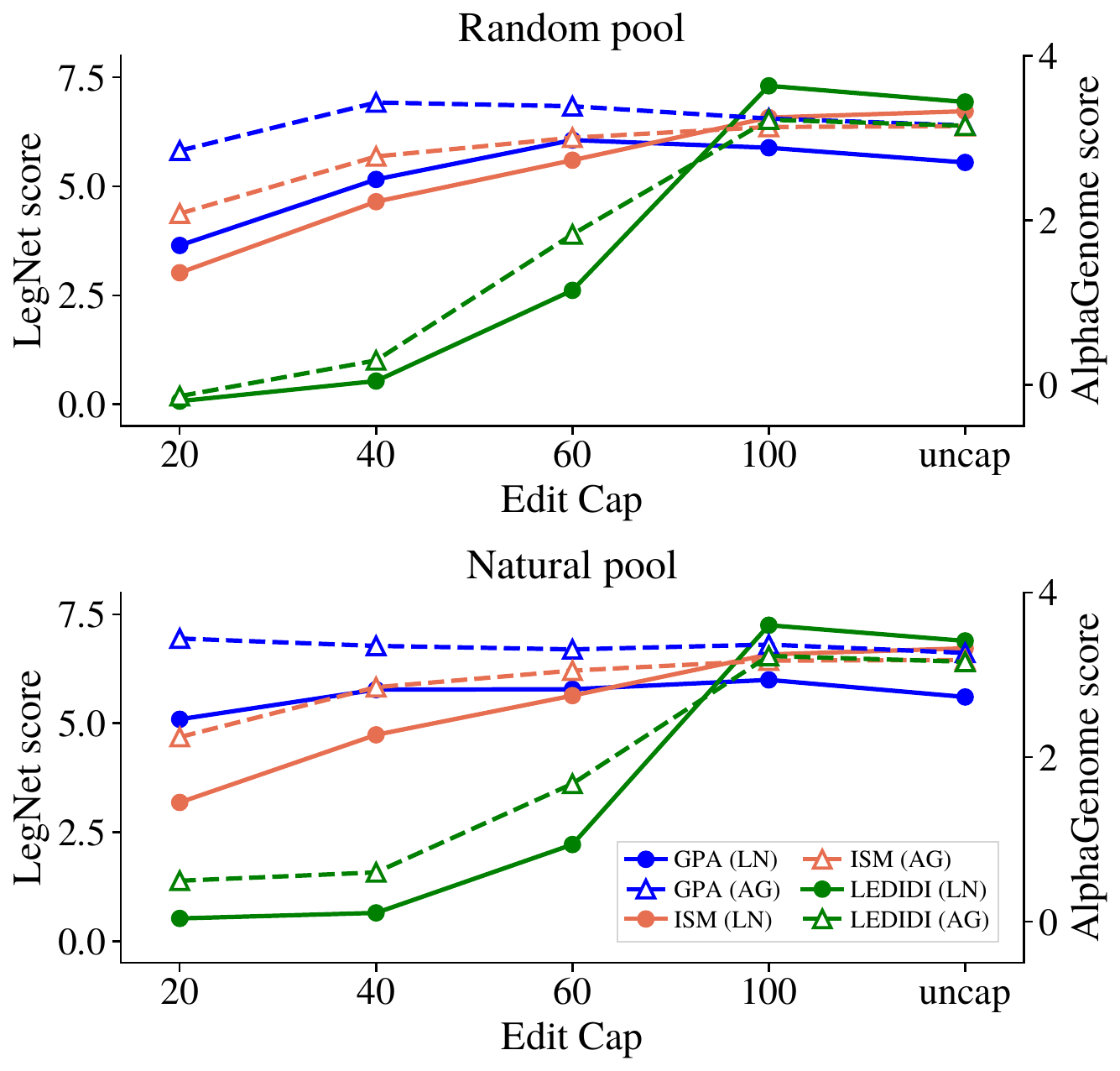}
\end{minipage}\hfill
\begin{minipage}[c]{0.48\linewidth}
  \centering
  \small
  \setlength{\tabcolsep}{3pt}
  \renewcommand{\arraystretch}{1.20}
  \resizebox{\linewidth}{!}{%
  \begin{tabular}{@{} r ccc @{\hspace{0.7em}} ccc @{}}
  \toprule
   & \multicolumn{3}{c}{LN/AG ratio $\downarrow$} & \multicolumn{3}{c}{Joint rank $\uparrow$} \\
  \cmidrule(lr){2-4}\cmidrule(lr){5-7}
  edits & \gpa{} & \ism{} & \ledidi{} & \gpa{} & \ism{} & \ledidi{} \\
  \midrule
  \multicolumn{7}{l}{\textsc{Random pool}} \\[1pt]
  20    & \textbf{1.281} & 1.450 & ---            & \textbf{1.042} & 0.956 & 1.002 \\
  40    & \textbf{1.504} & 1.675 & 1.793          & \textbf{1.089} & 0.907 & 1.004 \\
  60    & 1.791          & 1.864 & \textbf{1.429} & \textbf{1.055} & 0.928 & 1.017 \\
  100   & \textbf{1.819} & 2.100 & 2.269          & \textbf{1.281} & 0.968 & 0.751 \\
  uncap & \textbf{1.760} & 2.140 & 2.203          & \textbf{1.271} & 0.902 & 0.827 \\
  \midrule
  \multicolumn{7}{l}{\textsc{Natural pool}} \\[1pt]
  20    & 1.479          & 1.419          & \textbf{1.047} & 0.999          & 0.997          & \textbf{1.005} \\
  40    & 1.722          & 1.661          & \textbf{1.081} & 0.992          & \textbf{1.006} & 1.001          \\
  60    & 1.747          & 1.847          & \textbf{1.322} & \textbf{1.058} & 0.933          & 1.009          \\
  100   & \textbf{1.781} & 2.074          & 2.245          & \textbf{1.271} & 0.957          & 0.772          \\
  uncap & \textbf{1.715} & 2.113          & 2.182          & \textbf{1.318} & 0.881          & 0.801          \\
  \bottomrule
  \end{tabular}%
  }
\end{minipage}

\caption{\textbf{Joint LegNet/AlphaGenome behavior across editing budgets.}
All methods optimize LegNet K562 (LN) and are evaluated by a held-out AlphaGenome-derived K562 oracle (AG). Curves show per-pool behavior across edit budgets; tables report LN/AG ratio and joint rank. LN/AG summarizes the relative oracle scores when AG is positive. Joint rank combines higher AG scores with lower LN scores and is interpreted alongside the AG predictions. Best per row bolded; the ratio is omitted when mean AG is negative.}
\label{fig:ism_ledidi}
\end{figure}

We next test whether population-scale sampling is less vulnerable to oracle-specific optimization than greedy single-sequence editing. On the LentiMPRA K562 task, all methods optimize LegNet K562 (LN), while outputs are evaluated by a held-out AlphaGenome K562 oracle (AG) that is never used during optimization (Appendix~\ref{app:ag_oracle}). Because AG is also a learned predictor, this is a cross-model transfer test rather than experimental validation.

We compare \gpa{} against \ism{} \citep{vaishnav2022evolution} and \ledidi{} \citep{schreiber2025programmatic} on random and natural 5{,}000-sequence seed pools under edit-budget caps of 20, 40, 60, and 100, plus each method's best final checkpoint. Figure~\ref{fig:ism_ledidi} reports LN/AG ratio and a joint-rank score (per-cap, every sequence in $\gpa\cup\ism\cup\ledidi$ is jointly ranked by AG $\uparrow$ and LN $\downarrow$; we report each method's mean rank in $[0,2]$, higher = better); we assess cross-oracle transfer using the held-out AG predictions and treat the ratio and joint rank as additional diagnostics.

On the random seed pool, \gpa{} has the best joint-rank score at every edit budget. On the natural seed pool, \ledidi{} has LN/AG ratios closer to 1 at small edit budgets, reflecting limited movement from the natural seeds rather than high held-out activity. The joint-rank score is similar at 20 and 40 edits and favors \gpa{} at caps of 60 and above. At larger edit budgets, \ledidi{} increases LN while its joint-rank score decreases. Because the joint score explicitly favors lower LN, this decrease alone does not establish a reduction in AG-predicted activity. We interpret it together with the AG predictions when assessing transfer beyond the optimization oracle. Full wall-time results are reported in Appendix~\ref{app:ism_full}.


\subsection{Activity--naturalness trade-off on Gosai HepG2 enhancers}\label{sec:results:smc}

\begin{table}[tb]
\caption{\textbf{Gosai HepG2 sequence-design benchmark.} Published baseline rows are reproduced from Table 5 of \citet{paniouli2025}. The lower design block reports \gpa{} and a \drakes{} with-KL rerun, each evaluated on 640 sequences selected from 5{,}000 candidates per seed using the same composite rule. Published rows retain their original generation and selection protocols. Pred-Activity and App-Log-Lik are within-run medians; entries are averaged across three seeds. Direct JASPAR comparisons are restricted to methods evaluated with the same scoring implementation. Standard deviations are in Appendix Table~\ref{tab:results_std}; the full temperature sweep and matched controls are in Appendix~\ref{app:gosai_full}.}
\label{tab:results}
\centering
\small
\setlength{\tabcolsep}{0pt}
\renewcommand{\arraystretch}{1.05}
\begin{tabular}{@{}l@{\hspace{1pt}}c@{\hspace{2pt}}c@{\hspace{2pt}}c@{\hspace{2pt}}c@{\hspace{2pt}}c@{}}
\toprule
Method & Pred-Activity $\uparrow$ & ATAC-Acc $\uparrow$ (\%) & 3-mer Corr $\uparrow$ & JASPAR Corr $\uparrow$ & App-Log-Lik $\uparrow$ \\
\midrule
Pretrained                       & 0.17           & 1.5           & $-$0.061       & 0.249          & $-$261          \\
CG                               & 3.30           & 0.0           & $-$0.065       & 0.212          & $-$266          \\
CFG                              & 5.04           & 92.1          & 0.746          & 0.864          & $-$265          \\
DRAKES w/o KL                    & 6.44           & 82.5          & 0.307          & 0.557          & $-$281          \\
DRAKES                           & 5.61           & 92.5          & 0.887          & 0.911 & $-$264          \\
SGDD ($\beta=30$)                & 8.85           & 90.9          & 0.470          & 0.466          & $-$263          \\
SGDD ($\beta=50$)                & 9.32  & 96.4          & 0.370          & 0.398          & $-$269          \\
SVDD ($N=8$)                     & 6.57           & 67.4          & 0.813          & 0.753          & $-$258          \\
SVDD ($N=16$)                    & 6.89           & 84.3          & 0.891          & 0.834          & $-$260          \\
SMC$_{\text{amot}}$ ($N=1$)      & 5.40           & 82.1          & 0.653          & 0.778          & $-$259          \\
SMC$_{\text{amot}}$ ($N=8$)      & 6.35           & 95.8          & 0.736          & 0.845          & $-$261          \\
SMC$_{\text{amot}}$ ($N=16$)     & 6.68           & 97.6 & 0.796          & 0.886          & $-$261          \\
\midrule
\drakes{} (matched selection)    & 5.88           & 93.1          & 0.914          & 0.929          & $-$250          \\
\gpa{} ($\beta_*=3$)             & 6.11           & 93.1          & 0.951          & 0.897          & $-$278          \\
\gpa{} ($\beta_*=10$)            & 7.87           & 86.8          & 0.857          & 0.770          & $-$261          \\
\midrule
\emph{No-reward control + selection} & \emph{0.51} & \emph{2.7} & \emph{0.665} & \emph{0.817} & \emph{$-$245} \\
\bottomrule
\end{tabular}
\end{table}

We next compare \gpa{} to reward-guided and SMC-based samplers on Gosai HepG2 using the protocol of \citet{paniouli2025}, which reports held-out gReLU activity, ATAC accessibility, $k$-mer and motif correlations to high-expression references, and approximate log-likelihood under the pretrained model. \gpa{} uses the same MDLM backbone as above, the \drakes{} split-oracle as the design-time activity head, three seeds, and top-640-by-composite selection from a $5{,}000$-particle population initialized from uniform random sequences. This initialization is an experimental search choice and differs from sampling the initial population from $\pi_0=p_\theta$ in the ideal annealed-SMC construction. This is a single-cell (HepG2) task, so $\mathrm{pw}=0$ and no explicit GC-centering term is used. The temperature sweep uses $K=8$, DPS, and $\lambda=1$, with these settings held fixed across $\beta_*$. Table~\ref{tab:results} reports $\beta_*=3$ and $10$ as inference-time operating points of the same frozen generator, alongside a no-reward control evaluated with the same selection rule. The full temperature sweep is reported in Appendix~\ref{app:gosai_full}. Additional configurations at $\beta_*=25$ and $50$ use archive-based selection and are reported separately in Appendix~\ref{app:gosai_full}.

With the remaining inference settings fixed, increasing $\beta_*$ from $3$ to $10$ raises predicted activity from $6.11$ to $7.87$, while 3-mer correlation decreases from $0.951$ to $0.857$. In the candidate-count- and selection-matched comparison, \gpa{} at $\beta_*=3$ reaches higher predicted activity than \drakes{} with KL ($6.11$ versus $5.88$), the same reported ATAC accessibility ($93.1\%$), and higher 3-mer correlation ($0.951$ versus $0.914$). \drakes{} retains higher JASPAR correlation ($0.929$ versus $0.897$) and approximate log-likelihood ($-250.1$ versus $-277.6$). The matched comparison therefore shows an activity--fidelity trade-off. The GPA temperature sweep characterizes several operating points obtained without updating the generator.

Approximate log-likelihood quantifies the probability assigned to the evaluated sequences by the pretrained model. It does not measure a distance between the generated distribution and the prior or establish regulatory function. The selected no-reward control has high approximate log-likelihood ($-245$) despite low predicted activity ($0.51$) and ATAC accessibility ($2.7\%$), illustrating that these metrics capture different properties.

Our implementation does not reproduce the published JASPAR value for the pretrained reference. We therefore restrict direct JASPAR comparisons to methods evaluated with the same scoring implementation and use the remaining published values as context. Appendix~\ref{app:gosai_full} reports the fixed-size random-versus-selected comparisons and the matched \drakes{} evaluation. These controls distinguish the performance of the generated populations from the contribution of downstream selection.


\subsection{Cell-type-specific promoter design on the 3-cell benchmark}\label{sec:results:promoter}

\begin{table}[!t]
\caption{\textbf{Cell-type-specific promoter design on the Reddy MPRA benchmark.} Both methods select the top 128 sequences by predicted target activity. \ctrldna{} uses the R200 PPO policy; \gpa{} uses the universal inference-time recipe. Values are mean(std) across 5 seeds.}
\label{tab:cell_results}
\centering
\small
\setlength{\tabcolsep}{5pt}
\renewcommand{\arraystretch}{1.05}
\begin{tabular*}{\linewidth}{@{\extracolsep{\fill}} l l c c c c c @{}}
\toprule
Cell & Method & Seeds & Target & Composite & Shannon & Motif Corr \\
\midrule
\multirow{2}{*}{JURKAT} & \ctrldna{} R200  & 5 & 5.68\,(0.48)          & 4.04\,(0.44)          & \textbf{1.64\,(0.07)} & 0.78\,(0.06)          \\
                        & \gpa{} universal & 5 & \textbf{8.37\,(0.09)} & \textbf{6.32\,(0.10)} & 1.53\,(0.10)          & \textbf{0.91\,(0.01)} \\
\midrule
\multirow{2}{*}{K562}   & \ctrldna{} R200  & 5 & 6.02\,(0.06)          & \textbf{5.01\,(0.08)} & \textbf{1.69\,(0.01)} & 0.80\,(0.04)          \\
                        & \gpa{} universal & 5 & \textbf{7.00\,(0.01)} & 4.76\,(0.03)          & 1.63\,(0.05)          & \textbf{0.84\,(0.03)} \\
\midrule
\multirow{2}{*}{THP1}   & \ctrldna{} R200  & 5 & 4.16\,(0.26)          & 2.15\,(0.18)          & \textbf{1.79\,(0.03)} & 0.70\,(0.09)          \\
                        & \gpa{} universal & 5 & \textbf{4.52\,(0.04)} & \textbf{2.44\,(0.03)} & 1.60\,(0.16)          & \textbf{0.82\,(0.04)} \\
\bottomrule
\end{tabular*}
\end{table}

Finally, we compare \gpa{} to RL fine-tuning on the Reddy MPRA promoter benchmark, with $250$ bp promoters measured in JURKAT, K562, and THP1 cells. \ctrldna{} fine-tunes a separate constrained PPO policy for each cell type on a HyenaDNA backbone. \gpa{} uses the same pretrained HyenaDNA backbone with one universal inference-time recipe across all three cells ($\mathrm{pw}=0.35$, $\lambda=1.0$; Appendix~\ref{app:hyper}). Following \ctrldna{}, candidate pools are ranked by predicted target activity, the top 128 sequences are selected, and performance is reported using target activity, composite activity-specificity score, Shannon diversity, and motif correlation.

\gpa{} achieves higher target activity and motif correlation than \ctrldna{} in all three cell types, and higher composite score in JURKAT and THP1. This comparison is useful because \ctrldna{} trains a separate PPO policy for each target cell type, whereas \gpa{} uses one frozen HyenaDNA prior and one inference-time recipe across all three cells. The result therefore supports the backbone-interface claim: the same population-annealing loop can be reused with an autoregressive generator, rather than being tied to masked discrete diffusion. The remaining gaps are also clear. \ctrldna{} achieves higher Shannon diversity in all three cells and higher K562 composite score, indicating better off-target suppression at that operating point. On K562, \gpa{} has higher predicted target activity but a lower composite activity--specificity score; its lower Shannon diversity is a separate limitation. We use the same $\mathrm{pw}$ across all three cells to test a universal inference-time recipe rather than per-cell hyperparameter tuning.

\section{Conclusion}\label{sec:conc}

We presented \gpa{}, an outer population-annealing procedure for biological sequence design with frozen generative models. GPA uses established reward tilting, ESS adaptation, and resampling, while separating these operations from generator-specific sequence mutations. We evaluated this construction across enhancer and promoter tasks, with masked discrete-diffusion and autoregressive generators, and characterized its activity--specificity--fidelity trade-offs at population scale. The resulting evidence identifies useful operating regimes and distinguishes the contributions of population search and downstream selection. GPA provides a reusable inference-time design procedure within the existing family of frozen-model steering methods, with competitive trade-offs rather than uniform superiority over specialized alternatives. 

All evaluation remains computational. Transfer to a held-out predictor does not exclude biases shared by the optimization and evaluation models, and sequence audits test only the properties they measure. Neither establishes experimental activity or specificity. The practical GPA configurations are evaluated as design procedures rather than exact samplers from the reward-tilted target. Experimental validation is needed to determine which computational trade-offs yield useful regulatory sequences.

\clearpage

\begin{ack}
We thank Alan Murphy and Masayuki Nagai for helpful discussions and feedback on
this work, and other members of the Koo Lab for comments on the manuscript. We
also thank the anonymous reviewers, whose comments on the submitted version
prompted the candidate-budget-matched comparison, the no-reward control, and the
expanded method comparison reported here.
\end{ack}

\bibliographystyle{plainnat}
\bibliography{references_final}

\clearpage
\appendix

\clearpage
\section{GPA variant summary}\label{app:variant_table}

The base sampler is the clean annealed-SMC reference. The variants used in experiments are practical controls; their interpretation is narrower because some modify the proposal and others modify the target or scalarized objective.

\begin{table}[h]
\caption{What each \gpa{} variant changes. The base sampler is the clean annealed-SMC reference. The variants used in experiments are practical controls, and the claim attached to each variant is correspondingly narrower.}
\label{tab:gpa_variants}
\centering
\small
\setlength{\tabcolsep}{3.5pt}
\renewcommand{\arraystretch}{1.15}
\begin{tabular}{lccccp{4.3cm}}
\toprule
Variant & Used & Proposal & Target & Grad. & Correct interpretation \\
\midrule
Base \gpa{} & reference & no & no & no & Annealed SMC for the reward-tilted prior under the assumptions of Sec.~\ref{sec:method:theory}. \\
\gpa{}-$K$ & yes & yes & no & no & Reward-shaped proposal selection; higher local oracle pressure at extra evaluation cost. \\
\gpa{}-DPS & yes & yes & no & yes & Gradient-biased proposal heuristic for differentiable oracles. \\
\gpa{}-GC & yes & yes & no & yes & Proposal-level GC control used in the enhancer benchmark recipe. \\
\gpa{}-$\lambda$ & yes & possible & yes & no & Diversity-regularized modified target. \\
\gpa{}-$\mathrm{pw}$ & yes & no & yes & no & Scalarized activity-specificity objective. \\
\bottomrule
\end{tabular}
\end{table}



\section{\gpa{} algorithm pseudocode}\label{app:algorithm}

Algorithm~\ref{alg:dpa} gives the core ESS-adaptive annealed SMC loop used by \gpa{}. The main text summarizes the loop in Fig.~\ref{fig:overview}; the pseudocode is placed here to keep the main methods section focused on the modeling choices and empirical claims.

\begin{algorithm}[h]
\caption{\gpa{}: ESS-adaptive annealed SMC at population scale. Temperature adaptation, reweighting and upsampling form the base sampler; masking, denoising and branch selection form the proposal. Optional recipe controls from Sec.~\ref{sec:method:ext} are marked \emph{(opt.)} and vanish from the loop when disabled. Note that $\alpha$ sets how far $\beta$ advances per step; it does \emph{not} gate resampling, which occurs at every step.}\label{alg:dpa}
\begin{algorithmic}[1]
\State \textbf{Input:} frozen generator $p_\theta$; frozen oracles $\{r_c\}$; target cell $\mathrm{tgt}$; off-targets $\mathcal{O}$ and penalty $\mathrm{pw}$; conformity weight $\lambda$; target temperature $\beta_*$; population $N$; ESS fraction $\alpha$; max steps $T$; stall tolerance $\epsilon$; mask fraction $\mathrm{nf}$; branch factor $K$; DPS strength $\eta$
\State \textbf{Annealed fitness:} $f(x;S)=r_{\mathrm{tgt}}(x)-\mathrm{pw}\cdot\frac{1}{|\mathcal{O}|}\sum_{c\in\mathcal{O}}r_c(x)-\lambda\,c(x;S)$
  \Comment{$c(\cdot)$: population conformity; $\lambda>0$ makes the target population-dependent}
\State $x^i\sim p_\theta$, a seed pool, or uniform random, for $i=1..N$; $\;\log w^i\!\leftarrow\!0$; $\;\beta\!\leftarrow\!0$; $\;S\!\leftarrow\!\{x^i\}$
\State $f^i \leftarrow f(x^i;S)$
\For{$t=0,\dots,T-1$}
    \State $\Delta\beta \leftarrow$ largest $\delta\in[0,\beta_*-\beta]$ with $\ESS(\log w + \delta f)\geq\alpha N$ \Comment{bisection, \citet{delmoral2012adaptive}}
    \If{$\Delta\beta<\epsilon$} \textbf{break} \Comment{schedule stalled; population already concentrated}
    \EndIf
    \State $\beta \leftarrow \beta+\Delta\beta$; \quad $\log w^i \mathrel{+}= \Delta\beta\, f^i$
    \State $a^{1:N}\leftarrow\textsc{SystematicResample}(w)$; $\;x^i\leftarrow x^{a^i}$; $\;f^i\leftarrow f^{a^i}$; $\;\log w^i\leftarrow 0$
      \Comment{unconditional: the schedule already pinned $\ESS$ at $\alpha N$}
    \State $M^i\sim\mathrm{Bernoulli}(\mathrm{nf})^{L}$; $\;\tilde{x}^i\leftarrow x^i$ with $\tilde{x}^i_\ell\leftarrow\texttt{[MASK]}$ for $\ell\in M^i$
    \State $\ell^i \leftarrow \log p_\theta(\cdot\mid\tilde{x}^i)$ \Comment{one forward pass; no gradient through $p_\theta$}
    \State \emph{(opt.\ DPS)} $g\leftarrow\nabla_{\ell}\,r_{\mathrm{tgt}}(\mathrm{GS}_\tau(\ell^i))$; $\;\ell^i\leftarrow\ell^i+\eta\,g/\lVert g\rVert_F$
      \Comment{relaxed \emph{complete} sequence; \emph{proposal only}, never the weight}
    \State $y^{i,1..K}\sim\mathrm{Cat}(\mathrm{softmax}(\ell^i))$ at positions $M^i$ only \Comment{$K$ draws share the one forward pass}
    \State \emph{(opt.\ $K>1$)} $k^\star\leftarrow\arg\max_k r_{\mathrm{tgt}}(y^{i,k})$; \quad $x^i\leftarrow y^{i,k^\star}$
    \State $S\leftarrow\{x^i\}$; $\;f^i\leftarrow f(x^i;S)$ \Comment{the winner's score is cached from branch scoring}
    \If{$\beta=\beta_*$} \textbf{break} \EndIf
\EndFor
\State \textbf{Return:} the population $\{x^i\}$ as the design pool
\end{algorithmic}
\end{algorithm}

Three points where this pseudocode corrects the version in the submitted manuscript, none of which changes any reported experiment. First, \textbf{resampling is unconditional}. The submitted pseudocode guarded upsampling with \texttt{if} $\ESS<\alpha N$, which is unreachable: because $\Delta\beta$ is chosen as the largest increment keeping $\ESS\geq\alpha N$, the post-reweighting $\ESS$ sits at the $\alpha N$ floor at every step. The implementation resamples the full population every step, and $\alpha$ controls the size of the temperature increment, not the frequency of resampling. Second, we state the implemented \textbf{stopping condition} $\Delta\beta<\epsilon$ with $\epsilon=10^{-4}$. Third, \textbf{DPS biases the proposal only} and never enters the incremental weight, which is why the leave-one-out arm of Appendix~\ref{app:gosai_full} can remove it without changing the annealed target; with $K=1$ and DPS disabled, the loop reduces to textbook adaptive annealed SMC for the target of Eq.~\ref{eq:tilted}.

With $K>1$, the $\arg\max$ branch selection induces an order-statistic proposal that we do not correct for in the weights, and with $\lambda>0$ the target depends on the current population. Both are deliberate, disclosed departures from an exact sampler for a fixed $\pi_{\beta}$; see Sec.~\ref{sec:method:theory} and Appendix~\ref{app:K}.


\clearpage
\section{Standard SMC statements and proof sketches}\label{app:theory}

This appendix collects the formal statements used in Sec.~\ref{sec:method:theory}. These are standard facts from annealed SMC, adaptive SMC, order statistics, and convex duality. The paper does not claim a new SMC theorem. The contribution is the way these pieces are used for fixed-prior, oracle-guided biological sequence design, where the SMC population is itself the returned design pool. We separate the base annealed-SMC target from practical modifications, including $K$-branch proposal selection, gradient-biased proposals, and population-level penalties.

Throughout, $p_\theta$ denotes a pretrained generative model over sequences, $r:\mathcal{X}\to\mathbb{R}$ is an evaluable reward, and the reward-tilted target is
\[
    \pi_\beta(x)\propto p_\theta(x)\exp(\beta r(x)).
\]
For diffusion backbones, the mutation proposal is implemented by partial-mask~$\circ$~denoise; for autoregressive backbones, by partial-context resampling. The exact convergence statements below use standard annealed-SMC assumptions on the mutation kernels. The implemented proposals should be read as prior-anchored approximations whose empirical behavior is evaluated in the Results.

\subsection{Convergence of the base annealed-SMC sampler}\label{app:smc}

\paragraph{Known result being used.}
Annealed SMC approximates a difficult target distribution by moving through a sequence of intermediate targets and maintaining a weighted particle approximation at each stage. We use the following theorem as the idealized reference point for the base \gpa{} sampler.

\begin{theorem}[Base annealed-SMC convergence; standard]\label{thm:smc-app}
Consider Algorithm~\ref{alg:dpa} with $K=1$, $\lambda=0$, and no gradient-biased proposal. Given:
\begin{enumerate}
\item[(A1)] The incremental importance weights have finite second moments along the annealing path.
\item[(A2)] The mutation kernels satisfy the standard annealed-SMC assumptions for the intermediate targets $\{\pi_{\beta_t}\}_{t=0}^T$.
\item[(A3)] The resampling rule is unbiased.
\end{enumerate}
Then for any bounded test function $\varphi$,
\[
    \sum_{i=1}^N w_T^i\varphi(x_T^i)
    \;\xrightarrow[N\to\infty]{\mathrm{prob}}\;
    \mathbb{E}_{\pi_{\beta_*}}[\varphi],
\]
with Monte Carlo error of order $\mathcal{O}(N^{-1/2})$ under the usual regularity conditions \citep{delmoral2006smc,naesseth2019elements}.
\end{theorem}

\begin{proof}[Proof sketch]
This is the standard convergence result for SMC samplers \citep{delmoral2006smc,naesseth2019elements}. $(A1)$ controls the variance of the incremental importance weights along the annealing path. By $(A2)$ and $(A3)$, the weighted particle system gives a consistent empirical approximation to each intermediate target, and the final weighted empirical average converges to the corresponding expectation under $\pi_{\beta_*}$ at the standard Monte Carlo rate.
\end{proof}

\paragraph{GPA-specific use.}
The GPA sampler proposes a generator-defined mutation kernel: partial-mask$\circ$denoise for diffusion backbones or partial-context resampling for autoregressive backbones. We therefore use Theorem~\ref{thm:smc-app} as an idealized SMC reference point. The implemented proposal is not claimed to be an exact $\pi_\beta$-invariant transition in all settings; its role is to restore diversity while keeping mutations tied to the pretrained prior.

\paragraph{What this gives us in practice.}
The $\mathcal{O}(1/\sqrt{N})$ rate formalizes the population-as-budget intuition: under the idealized SMC assumptions, more particles reduce Monte Carlo error in empirical averages over the reward-tilted target. In sequence design, the same population is also the returned candidate pool, so larger $N$ gives more candidates for post-hoc selection. The $N$-axis ablation in Appendix~\ref{app:n_sweep} tests how this scaling appears in the empirical design metrics.

\subsection{ESS-adaptive schedule}\label{app:ess}

\paragraph{Known result being used.}
Adaptive SMC can choose the next temperature using the post-reweighting effective sample size instead of fixing the full annealing path in advance \citep{delmoral2012adaptive}. We use this standard construction to set the reward tilt in \gpa{}.

The effective sample size after an incremental tilt $\Delta$ is
\[
    \ESS(\Delta)
    =
    \frac{\left(\sum_i w_t^i e^{\Delta r(x_t^i)}\right)^2}
    {\sum_i \left(w_t^i e^{\Delta r(x_t^i)}\right)^2}.
\]
As $\Delta$ increases, the weights concentrate on higher-reward particles and the ESS decreases. The adaptive schedule chooses the largest step that keeps the post-tilt ESS above a prescribed threshold $\alpha N$. This matters in sequence design because the reward distribution evolves during sampling: early populations admit larger temperature steps, while later populations require smaller steps once high-reward particles have concentrated. The adaptive schedule avoids choosing a global temperature path that is too conservative early in sampling and too aggressive later.

\begin{lemma}[ESS-adaptive schedule; standard adaptive SMC]\label{lem:ess-app}
Let $\Delta\beta_t$ be chosen by bisection so that the post-tilt ESS is at least $\alpha N$, for $\alpha\in(0,1)$. Under the assumptions of Theorem~\ref{thm:smc-app} and the regularity conditions of adaptive SMC, the resulting random temperature schedule is consistent in the large-$N$ limit \citep{delmoral2012adaptive}.
\end{lemma}

\begin{proof}[Proof sketch]
The ESS is monotone non-increasing in the temperature increment under the standard adaptive-SMC conditions. Bisection therefore identifies the largest admissible step up to numerical tolerance. As $N$ grows, the empirical reward distribution converges to its population counterpart along the annealing path, so the adaptive schedule converges to the corresponding deterministic limiting schedule. The SMC consistency conclusion then follows from the adaptive-SMC results of \citet{delmoral2012adaptive}.
\end{proof}

\paragraph{GPA-specific use.}
We use $\alpha=0.5$ throughout, a common default in SMC implementations \citep{liuchen1995}. This setting allows the weights to concentrate between resampling events while limiting collapse to a small number of dominant particles. Sensitivity to $\alpha\in[0.3,0.8]$ is reported in Appendix~\ref{app:hyper}.

\subsection{Branch factor $K$: order-statistic proposal shaping}\label{app:K}

\paragraph{Known result being used.}
Selecting the highest-reward sample among $K$ iid proposals induces the standard maximum order-statistic distribution. In \gpa{}, this gives a simple way to describe the effect of $K$-branching: it biases the mutation proposal toward higher-reward candidates.

\begin{proposition}[Order-statistic proposal]\label{prop:K-app}
Let $q(x'\mid x)$ be a proposal kernel on $\mathcal{X}$ and let $r:\mathcal{X}\to\mathbb{R}$ be an evaluable reward. At state $x$, draw $Y_1,\ldots,Y_K\sim q(\cdot\mid x)$ iid and retain the proposal with the highest reward. Assuming no ties for simplicity, the induced proposal density is
\begin{equation}\label{eq:qK}
    q_K(x'\mid x)
    =
    K q(x'\mid x)\,[F_q(r(x')\mid x)]^{K-1},
\end{equation}
where
\[
    F_q(\rho\mid x)=\Pr_{Y\sim q(\cdot\mid x)}[r(Y)\leq \rho].
\]
For $K=1$, $q_K=q$. For $K>1$, the proposal is biased toward states with higher reward under the local proposal distribution.
\end{proposition}

\begin{proof}
This is the standard density of the maximum order statistic applied to the scalar random variable $r(Y)$. A retained proposal at $x'$ requires one proposal to land at $x'$ and the remaining $K-1$ proposals to have reward at most $r(x')$. Summing over which of the $K$ proposals is retained gives the factor $K$, yielding Eq.~\ref{eq:qK}.
\end{proof}

\paragraph{GPA-specific interpretation.}
In \gpa{}, $K$ is a proposal-selection parameter. Drawing multiple proposals and keeping the highest-reward one reduces wasted local proposals and increases local reward pressure. Operationally, $K$ trades additional oracle evaluations for a more selective local mutation step. However, this changes the proposal distribution; it does not preserve the base target $\pi_\beta$ without an additional correction. We therefore report recipes with their chosen $K$ and treat $K>1$ as a deliberate proposal modification. This is why the main text describes $K$ as proposal shaping, not as a target-preserving reparameterization of $\beta$.

\paragraph{Empirical signature.}
The $K$-sweep in Appendix~\ref{app:ucb_scaling} tests whether increased proposal branching improves the matched-output-budget metrics. Because $K$ changes the proposal distribution, its effect is empirical and benchmark-dependent.

\subsection{$\mathrm{pw}$ as a Lagrangian-style scalarization}\label{app:lagrangian}

\paragraph{Known result being used.}
Linear penalties are the standard Lagrangian form for constrained optimization. We use this interpretation to connect the off-target penalty weight $\mathrm{pw}$ to a relaxed activity--specificity trade-off.

\begin{proposition}[Lagrangian form of the relaxed off-target constraint]\label{prop:lagr-app}
Consider the relaxed problem over distributions on $\mathcal{X}$ that maximizes expected target reward subject to an upper bound on expected average off-target reward:
\[
    \max_{\mu}
    \mathbb{E}_{x\sim\mu}[r_{\mathrm{target}}(x)]
    \quad\text{subject to}\quad
    \mathbb{E}_{x\sim\mu}\left[
    \frac{1}{|\mathcal{O}|}\sum_{c\in\mathcal{O}} r_c(x)
    \right]\leq \tau .
\]
The Lagrangian contains the scalarized reward
\[
    r_{\mathrm{pw}}(x)
    =
    r_{\mathrm{target}}(x)
    -
    \mathrm{pw}\cdot \frac{1}{|\mathcal{O}|}
    \sum_{c\in\mathcal{O}} r_c(x),
\]
where $\mathrm{pw}\geq0$ is the multiplier on the off-target constraint. As $\tau$ varies over the feasible range, the corresponding multipliers $\mathrm{pw}(\tau)$ define a family of scalarized objectives along the activity--specificity trade-off, under the usual convex-duality assumptions for the relaxed problem \citep{boyd2004convex}.
\end{proposition}

\begin{proof}[Proof sketch]
The result follows by forming the Lagrangian for the relaxed constrained problem. The multiplier on the off-target constraint appears exactly as the coefficient on the average off-target reward. Standard convex-duality results apply to the relaxed problem under the usual feasibility and regularity assumptions \citep{boyd2004convex}.
\end{proof}

\paragraph{GPA-specific use.}
In the experiments, we do not claim to solve the full constrained discrete optimization problem. We use $\mathrm{pw}$ as an inference-time scalarization parameter that can be swept without retraining the generator or oracle. This interpretation explains why $\mathrm{pw}$ is a useful knob: it indexes a family of scalarized objectives that trade target activity against average off-target activity. In practice, this lets us sweep specificity pressure at inference time while holding the generator, oracle, and sampling procedure fixed.

\paragraph{Empirical signature.}
The $\mathrm{pw}$ sweep tests whether the scalarized objective moves designs along the observed activity--specificity trade-off. Monotonicity is expected for the relaxed convex formulation, but the empirical sequence-design problem is discrete and model-dependent; we therefore report the observed trade-off directly.

\subsection{Backbone and oracle interface}\label{app:agnostic}

\paragraph{Known result being used.}
The standard SMC statement is agnostic to where the proposal kernel and reward function come from, once the assumptions of the theorem are satisfied. Thus, changing the generator or oracle does not require a new derivation if the new proposal satisfies the same mutation-kernel assumptions and the reward remains evaluable with stable incremental weights.

\begin{remark}[Backbone and oracle interface]\label{rem:agnostic-app}
The algorithmic interface consists of a generator-defined mutation proposal and an evaluable scalar reward. The formal convergence statement continues to apply under the assumptions of Theorem~\ref{thm:smc-app}. In practice, changing backbones changes the proposal distribution and can change mixing, runtime, and empirical design quality. Our experiments evaluate this interface across the specific backbones and oracles reported in the main text.
\end{remark}

\paragraph{GPA-specific use.}
This interface is useful because \gpa{} does not require retraining the generator when the reward changes. It also allows different generator classes to be used when they expose an appropriate mutation or resampling operation. This is an empirical portability claim, not a guarantee that every sequence generator will mix well under the same hyperparameters.


\clearpage
\section{Method-family comparison}\label{app:method_compare}

Table~\ref{tab:method_compare} gives a qualitative comparison of method families under the design requirements emphasized in this paper. These axes correspond to practical choices a user faces when applying a design method: whether the method returns a pool, whether it stays tied to a learned prior, whether it can use black-box rewards, whether selection pressure can be adjusted at inference time, whether constraints can be added at inference time, and whether the same procedure can be reused across generator classes. The axes were selected to surface trade-offs we observed in practice; they are not intended as a model-independent specification of what every sequence-design sampler must support. Because these are method-family summaries, the entries should be read as typical behavior rather than definitive statements about every possible implementation. The distinguishing feature of \gpa{} is the combination of these properties in a single frozen-generator inference loop, rather than any one axis in isolation.

We classify methods along two descriptive columns and six binary axes. The descriptive columns record \emph{reward access} (what the method must be able to evaluate or differentiate), \emph{particles} (how many sequences are carried jointly, and whether they carry importance weights), and \emph{tempering} (whether a reward temperature is annealed, and whether the schedule is fixed in advance or chosen adaptively). The binary axes are \emph{prior-anchored proposals} (are mutations or samples tied to a pretrained sequence generator?), \emph{test-time trade-off control} (can selection pressure or scalar objective terms be changed at inference time without retraining?), \emph{composable constraints} (can additional scalar reward terms be added without retraining?), \emph{backbone interface} (can the method be reused across generator classes, such as discrete diffusion or autoregressive models, without re-deriving the algorithm?), \emph{population output} (does the method naturally return a large pool of designs from one run?), and \emph{regulatory DNA} (was the method evaluated on regulatory DNA design as published?). Two axes separate \gpa{} from the rest of the population-based group: the tempering schedule is chosen by ESS rather than fixed in advance, and the population is the returned design object rather than a means of producing a small number of samples.

\begin{table}[h]
\caption{Qualitative method-family comparison, grouped by what the method changes at test time. Columns: Reward = what the method needs from the reward model; Particles = sequences carried jointly, and whether importance-weighted (wtd.) or not (unwtd.), with MH marking a Metropolis--Hastings-corrected chain; Tempering = reward-temperature schedule; Pr.\ = prior-anchored proposals; TT = test-time trade-off control; Co.\ = composable constraints; Bb.\ = reusable across generator backbones; Pool = returns a large candidate population; DNA = evaluated on regulatory DNA design as published. \cmark{} = typical support, \xmark{} = typically absent, \pmark{} = partial or implementation-dependent. Entries describe published practice, not impossibility claims. For \gpa{}, black-box compatibility refers to the base sampler; the optional gradient-biased proposal requires oracle gradients. GFlowNets are listed separately from RL fine-tuning because they train an amortized reward-proportional sampler rather than fine-tuning a generator by RL.}
\label{tab:method_compare}
\centering
\scriptsize
\setlength{\tabcolsep}{3pt}
\renewcommand{\arraystretch}{1.15}

\begin{tabular}{llllcccccc}
\toprule
Method & Reward & Particles & Tempering & Pr. & TT & Co. & Bb. & Pool & DNA \\
\midrule
\multicolumn{10}{l}{\emph{Train-time: the generator or a policy is changed}}\\
\drakes{}~\citep{drakes2024} & diff.\ $+$ KL & --- & --- & \pmark & \xmark & \pmark & \xmark & \xmark & \cmark \\
\ctrldna{}~\citep{ctrldna2025} & black-box & --- & --- & \pmark & \xmark & \pmark & \xmark & \xmark & \cmark \\
TACO~\citep{taco2024} & black-box & --- & --- & \pmark & \xmark & \pmark & \xmark & \xmark & \cmark \\
GFlowNets~\citep{jain2022gflownetbio} & black-box & --- & --- & \pmark & \xmark & \pmark & \pmark & \cmark & \pmark \\
\midrule
\multicolumn{10}{l}{\emph{Test-time, single trajectory}}\\
CG / CFG guidance & grad.\ / cond. & 1 & --- & \cmark & \pmark & \xmark & \pmark & \xmark & \cmark \\
\ledidi{}~\citep{schreiber2025programmatic} & gradient req. & 1 & --- & \xmark & \pmark & \cmark & \pmark & \xmark & \cmark \\
\ism{}~\citep{vaishnav2022evolution} & black-box, many & 1 & --- & \xmark & \pmark & \cmark & \cmark & \xmark & \cmark \\
\shortstack[l]{MCMC / score-guid.\\(DDRM, Langevin)} & grad.\ / score & 1 chain & \pmark & \pmark & \xmark & \pmark & \pmark & \pmark & \cmark \\
CSMC~\citep{csmc2026} & black-box & 1 chain, MH & --- & \cmark & \pmark & \cmark & \cmark & \xmark & \cmark \\
\midrule
\multicolumn{10}{l}{\emph{Test-time, population- or particle-based}}\\
\shortstack[l]{Beam / tree search (\evo{},\\ Proteina~\citep{geffner2025proteina}, \dnacraft{})} & black-box & beam, unwtd. & --- & \cmark & \xmark & \pmark & \pmark & \pmark & \cmark \\
\shortstack[l]{Genetic alg.\ (CMA-ES,\\ neuroevolution)} & black-box & pop., unwtd. & --- & \xmark & \xmark & \cmark & \cmark & \cmark & \pmark \\
\svdd{}~\citep{li2024svdd} & value fn. & $K$/step, unwtd. & --- & \cmark & \xmark & \xmark & \pmark & \xmark & \cmark \\
\smcamot{}~\citep{paniouli2025} & black-box & $\leq 16$, wtd. & fixed per level & \cmark & \pmark & \pmark & \pmark & \xmark & \cmark \\
Discrete FK~\citep{skreta2026discretefk} & black-box & moderate, wtd. & fixed / hand-set & \cmark & \pmark & \pmark & \pmark & \xmark & \xmark \\
\midrule
\textbf{\gpa{} (ours)} & black-box (grad.\ opt.) & $10^3$--$10^4$, wtd. & \textbf{ESS-adaptive} & \cmark & \cmark & \cmark & \pmark & \cmark & \cmark \\
\bottomrule
\end{tabular}
\end{table}

\paragraph{Interface combinations.}
A practical advantage of \gpa{} is that the mutation proposal, reward oracle, and scalar reward terms are specified separately. This modularity is a design property of the interface; it does not imply that all compatible combinations have been benchmarked or that they will behave similarly. Changing one component does not require retraining the generator, but empirical performance still depends on the generator proposal, the oracle, and the reward terms used in a given benchmark. Table~\ref{tab:gpa_matrix} separates combinations evaluated in this paper from combinations that are compatible with the same interface but not tested here.

\begin{table}[h]
\caption{Examples of mutation proposals, reward oracles, and scalar reward terms under the \gpa{} interface. \cmark{} = evaluated in this paper; \pmark{} = compatible with the interface but not evaluated here. Compatibility requires a usable mutation or resampling operation from the generator and an evaluable scalar reward.}
\label{tab:gpa_matrix}
\centering
\small

\begin{tabular}{
    m{2.9cm}
    m{4.2cm}
    m{4.7cm}
    c
}
\toprule
\textbf{Component} & \textbf{Example} & \textbf{Use in this paper} & \textbf{Status} \\
\midrule

Mutation proposal
& \shortstack[l]{MDLM partial-mask\\$\circ$denoise}
& Enhancer benchmarks
& \cmark \\

Mutation proposal
& \shortstack[l]{HyenaDNA partial-context\\resampling}
& Promoter benchmark
& \cmark \\

Mutation proposal
& \shortstack[l]{Dirichlet flow matching:\\partial re-noise $\circ$ re-integrate}
& \shortstack[l]{Feasibility run,\\Appendix~\ref{app:dfm}}
& \cmark \\

Mutation proposal
& DiMamba-style discrete diffusion
& \shortstack[l]{Not run; checkpoints\\unavailable}
& \pmark \\

Mutation proposal
& \shortstack[l]{SEDD / D3PM-style\\discrete diffusion}
& Not evaluated here
& \pmark \\

Mutation proposal
& \shortstack[l]{Causal LM resampling,\\e.g.\ \evo{}}
& Not evaluated here
& \pmark \\

\midrule

Reward oracle
& \shortstack[l]{LegNet / split-oracle\\activity model}
& \shortstack[l]{LentiMPRA and\\design-time scoring}
& \cmark \\

Reward oracle
& Enformer evaluation oracle
& \shortstack[l]{\dnacraft{} benchmark\\protocol}
& \cmark \\

Reward oracle
& gReLU MSE oracle
& \shortstack[l]{Gosai HepG2 / promoter\\comparisons}
& \cmark \\

Reward oracle
& AlphaGenome evaluation oracle
& \shortstack[l]{Held-out cross-oracle\\audit}
& \cmark \\

Reward oracle
& \shortstack[l]{Other evaluable black-box scorer}
& Not evaluated here
& \pmark \\

\midrule

Scalar reward term
& Off-target penalty $\mathrm{pw}$
& Multi-cell-type specificity
& \cmark \\

Scalar reward term
& \shortstack[l]{Population conformity\\penalty $\lambda$}
& Diversity regularization
& \cmark \\

Scalar reward term
& GC penalty / GC filter
& \shortstack[l]{\dnacraft{} and\\naturalness ablations}
& \cmark \\

Scalar reward term
& Edit-budget constraint
& \shortstack[l]{Cross-oracle edit-budget\\analysis}
& \cmark \\

\bottomrule
\end{tabular}
\end{table}


\clearpage
\section{Worked example: SMC walk-through with $N=8$}\label{app:walkthrough}

To make Algorithm~\ref{alg:dpa} concrete, we walk through one \gpa{} update on a toy population of $N=8$ particles. The example is illustrative: the scores and sequences are chosen for clarity, and the purpose is to show how reweighting, ESS adaptation, resampling, and mutation interact in a single SMC step.

\subsection{Score and reweight}

\begin{figure}[h]
\centering
\includegraphics[width=0.95\linewidth]{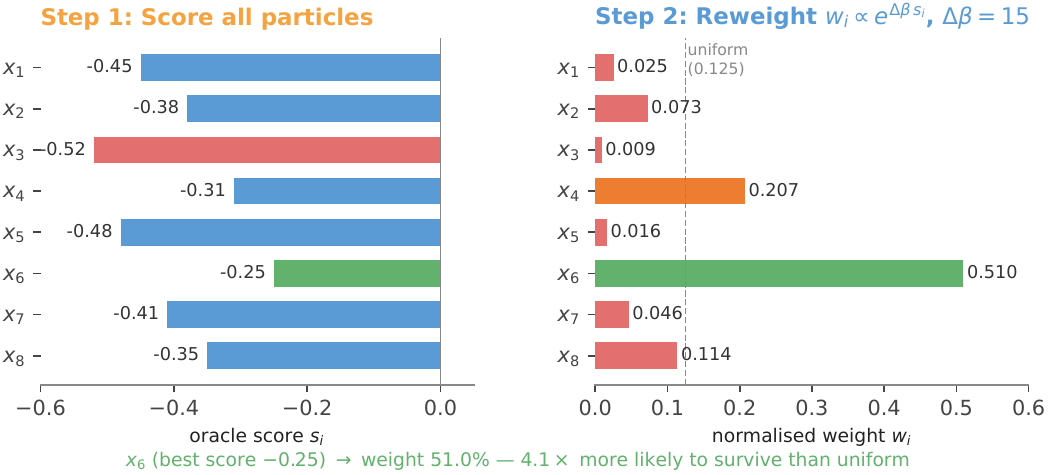}
\caption{Score and reweight on the $N=8$ toy example. \textbf{Left:} per-particle oracle scores $r_i$; $x_6$ has the highest score and $x_3$ the lowest. \textbf{Right:} normalized weights $w_i\propto\exp(\Delta\beta r_i)$ at $\Delta\beta=15$; uniform weight $1/N=0.125$ is shown as a dashed line.}
\label{fig:walkthrough-score}
\end{figure}

Let the eight particles $\{x^1,\dots,x^8\}$ have oracle scores $r_i$:
\begin{center}
\begin{tabular}{lcccccccc}
\toprule
$i$       & 1 & 2 & 3 & 4 & 5 & 6 & 7 & 8 \\
$r_i$     & $-0.45$ & $-0.38$ & $-0.52$ & $-0.31$ & $-0.48$ & $-0.25$ & $-0.41$ & $-0.35$ \\
\bottomrule
\end{tabular}
\end{center}
Suppose higher scores are preferred (true in our case for activity prediction) and take $\Delta\beta=15$. The unnormalized weights are
$\tilde w_i=\exp(\Delta\beta r_i)$ and the normalized weights that introduce a tilt to the distribution (Fig \ref{fig:walkthrough-score}) are:
$w_i=\tilde w_i/\sum_j\tilde w_j$:
\begin{center}
\begin{tabular}{lcccccccc}
\toprule
$i$        & 1 & 2 & 3 & 4 & 5 & 6 & 7 & 8 \\
$w_i$      & 0.025 & 0.073 & 0.009 & 0.207 & 0.016 & \textbf{0.510} & 0.046 & 0.114 \\
$w_i^2$    & 0.0006 & 0.0053 & 0.0001 & 0.0428 & 0.0003 & \textbf{0.2601} & 0.0021 & 0.0130 \\
\bottomrule
\end{tabular}
\end{center}

\subsection{Adapting $\Delta\beta$ by bisection on $\ESS$}

We now have:
\begin{equation}
\ESS \;=\; \frac{1}{\sum_i w_i^2}\;=\;\frac{1}{0.3241}\;\approx\;3.08, \qquad\frac{\ESS}{N}=0.39.
\end{equation}

The ESS-adaptive schedule chooses the largest $\Delta \beta$ such that $\text{ESS} \geq \alpha N$, up to numerical tolerance and the remaining distance to $\beta_*$. With $\alpha=0.5$, the target threshold is $\ESS_{\rm target}=4$. Algorithm~\ref{alg:bisect} shows the bisection used in this toy example.

\begin{algorithm}[h]
\caption{Bisection for $\Delta\beta$ given an ESS threshold}\label{alg:bisect}
\begin{algorithmic}[1]
\State \textbf{Input:} scores $\{r_i\}_{i=1}^N$, threshold $\alpha N$, range $[\Delta\beta_{\min}, \Delta\beta_{\max}]$, max iterations $T_{\rm bs}$
\For{$t=1,\dots,T_{\rm bs}$}
    \State $\Delta\beta_{\rm mid}\leftarrow(\Delta\beta_{\min}+\Delta\beta_{\max})/2$
    \State $w_i\leftarrow\exp(\Delta\beta_{\rm mid} r_i)/Z$, with $Z=\sum_j\exp(\Delta\beta_{\rm mid} r_j)$
    \State $\ESS\leftarrow1/\sum_i w_i^2$
    \If{$\ESS > \alpha N$}
        \State $\Delta\beta_{\min}\leftarrow\Delta\beta_{\rm mid}$ \Comment{larger tilt is still admissible}
    \Else
        \State $\Delta\beta_{\max}\leftarrow\Delta\beta_{\rm mid}$ \Comment{tilt is too large}
    \EndIf
\EndFor
\State \textbf{Return:} $\Delta\beta_{\min}$
\end{algorithmic}
\end{algorithm}

The bisection gives $\Delta\beta\approx11.7$, with $\ESS\approx4.0=\alpha N$. Note that our original choice of $\Delta\beta=15$ is more aggressive than what the adaptive schedule would choose.

\begin{figure}[h]
\centering
\includegraphics[width=0.65\linewidth]{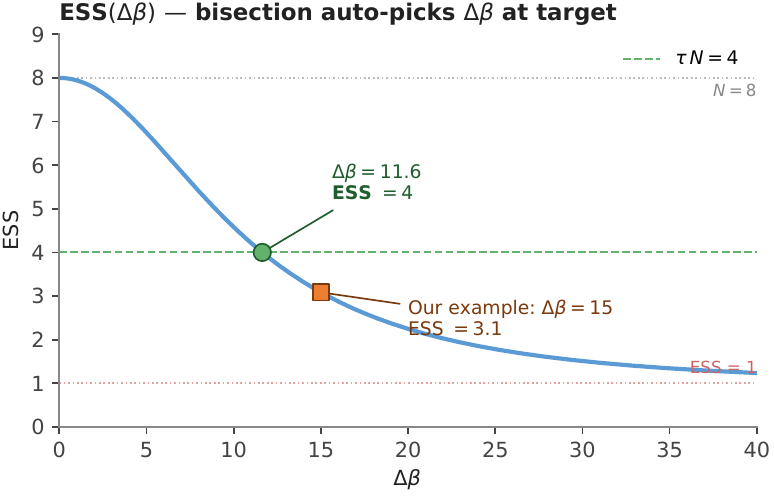}
\caption{$\ESS(\Delta\beta)$ for the $N=8$ toy oracle scores. The ESS decreases as the temperature increment increases because weight mass concentrates on higher-scoring particles. Bisection finds $\Delta\beta\approx11.7$, where the ESS reaches the threshold $\alpha N=4$. The illustrative value $\Delta\beta=15$ drops ESS below the target threshold.}
\label{fig:walkthrough-ess}
\end{figure}

\subsection{Selective upsampling: multinomial vs.\ systematic}

\paragraph{Multinomial.}
Multinomial upsampling draws copy counts $(c_1,\dots,c_N)\sim\mathrm{Multinomial}(N,w)$. The expected copy count is $\mathbb{E}[c_i]=Nw_i$, but the realized counts can have substantial sampling variance.

\paragraph{Systematic.}
Systematic upsampling lays the weights end-to-end on the unit interval $[0,1]$, where segment $i$ has width $w_i$. It then places $N$ evenly spaced pointers at positions $u+k/N$ for $k=0,\dots,N-1$, with $u\sim\mathrm{Uniform}[0,1/N)$. Particle $i$ receives one copy for each pointer that falls in its segment. This has the same expected copy counts as multinomial resampling but lower variance, and is the default in \gpa{}.

\begin{figure}[h]
\centering
\includegraphics[width=0.75\linewidth]{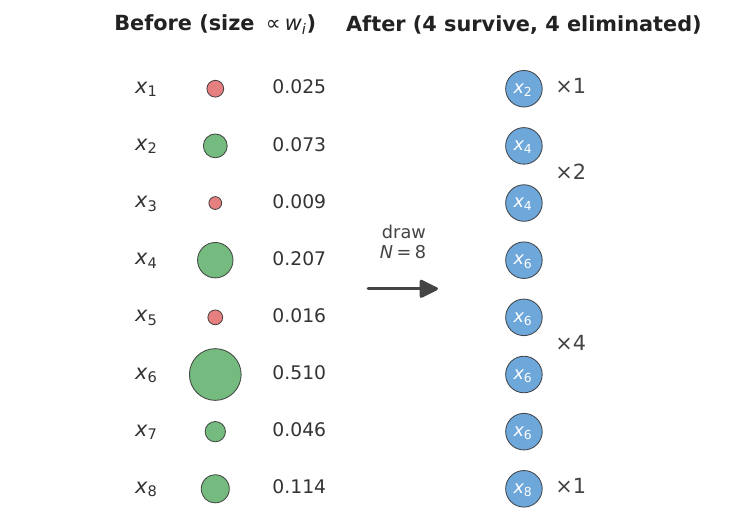}
\caption{Systematic upsampling of the $N=8$ toy example. \textbf{Left:} bubble area is proportional to $w_i$; green particles are retained and red particles are removed. \textbf{Right:} after selective upsampling, all retained particles have weight $1/N$; $x_6$ appears four times, $x_4$ twice, and $x_2$ and $x_8$ once each.}
\label{fig:walkthrough-resample}
\end{figure}

For the offset used in Fig.~\ref{fig:walkthrough-resample}, the eight pointers fall into the segments for particles $2,4,4,6,6,6,6,8$, giving the copy counts below:
\begin{center}
\begin{tabular}{lcccccccc}
\toprule
$i$       & 1 & 2 & 3 & 4 & 5 & 6 & 7 & 8 \\
copies    & 0 & 1 & 0 & 2 & 0 & 4 & 0 & 1 \\
\bottomrule
\end{tabular}
\end{center}
Particles $x^1,x^3,x^5,x^7$ are removed, while $x^6$ is duplicated four times. After resampling, all retained particles have weight $1/N$.

\subsection{Mutation: partial mask + denoise on a length-12 DNA toy}

After selective usampling, each retained particle is independently mutated by the generator-defined proposal. For a diffusion backbone, this can be implemented by randomly masking a fraction $\mathrm{nf}$ of positions and denoising with $p_\theta$. With $\mathrm{nf}=0.25$ on a length-12 toy sequence, three positions are masked:
\begin{center}
\begin{tabular}{ll}
\toprule
\textbf{Step}        & \textbf{Sequence} \\
\midrule
Before mutation                    & \texttt{ACGTATGCACGT} \\
Random mask 3 positions             & \texttt{AC?TA?GC?CGT} \\
Denoise via $p_\theta$              & \texttt{AC\textbf{T}TA\textbf{A}GC\textbf{A}CGT} \\
\midrule
Net edits                           & pos 3: G$\to$T; \, pos 6: T$\to$A; \, pos 9: C$\to$A \\
\bottomrule
\end{tabular}
\end{center}

This mutation step has two practical roles:
\begin{itemize}
\item \emph{Prior-anchored mutation.} The denoiser conditions on the unmasked context and samples replacements from the pretrained model, instead of drawing independent per-position mutations.
\item \emph{Diversity after resampling.} In this toy example, duplicated particles receive independent mask locations and denoising samples, so resampled copies can separate again after mutation.
\end{itemize}
The mask fraction $\mathrm{nf}$ controls the size of the local move: smaller values give more local proposals, while larger values produce broader proposals. For example, on a 200 bp enhancer, $\mathrm{nf}=0.05$ masks about 10 positions per mutation step.


\clearpage
\section{Related Work}\label{sec:related}

\paragraph{SMC and Feynman--Kac steering for diffusion models.}
Sequential Monte Carlo and Feynman--Kac formulations have been used as inference-time mechanisms for steering pretrained diffusion models. Twisted-Diffusion-Sampler \citep{tds2023} introduced SMC for continuous diffusion at small particle counts ($N\leq32$) using a first-order twist approximation of the reward. \citet{lee2025debiasing} extended SMC ideas to discrete diffusion with a debiasing identity for partial-mask$\circ$denoise kernels. \citet{paniouli2025} proposed SMC$_{\text{amot}}$, a twisted SMC method with a first-order Taylor reward expansion, evaluated on synthetic 2-D Gaussians, binarized MNIST, and HepG2 enhancers at $N=16$ with a fixed annealing schedule. \citet{selfrewarding2026} use SMC with model confidence as the reward, which is orthogonal to our oracle-driven setting. \citet{li2024svdd} propose Soft Value-based Decoding (\svdd{}), a derivative-free per-step value-tilted resampler that we benchmark against in \S\ref{sec:results:smc}. \sgdd{} \citep{sgdd2025} takes a different route to the same frozen-generator goal, casting reward-guided generation as discrete posterior sampling and alternating a likelihood step with a diffusion-prior step in a split-Gibbs scheme; it reaches the highest predicted activity in Table~\ref{tab:results} and the lowest $k$-mer and motif fidelity, which is the trade-off \gpa{} traverses with $\beta_*$. Feynman--Kac correctors provide a broader theoretical lens: \citet{skreta2025fk} formalize annealing, guidance, and product-of-experts inference as Feynman--Kac SMC for continuous diffusion; \citet{singhal2025fkst} cast inference-time scaling and steering of diffusion models in the same framework; and \citet{skreta2026discretefk} extend the framework to discrete masked diffusion via Doob $h$-transform-based correctors. We view Feynman--Kac SMC as the relevant theoretical language for this class of inference-time steering methods. What these methods share, and what separates them from \gpa{}, is that the particle system is defined on states \emph{inside} the denoising trajectory, so each needs a reward potential, twist, or value estimate on noisy states; \gpa{}'s particles are completed sequences throughout. Concurrent FK-style steering for protein \emph{structure} design \citep{hartman2025fkprotein} is complementary to the sequence-design setting considered here.

The methodological contribution is the biological sequence-design instantiation: ESS-adaptive scheduling, population-scale outputs, frozen generators as mutation proposals, and evaluation on regulatory-sequence design benchmarks. We do not claim a new SMC convergence theorem. In the benchmarks here, \gpa{} uses populations of 5{,}000 sequences, substantially larger than the small-particle SMC settings used in most prior diffusion-steering experiments. We treat the order-statistic branch factor $K$ as proposal shaping; it does not exactly preserve the base target $\pi_\beta$.

\paragraph{Clean-sample search with corruption--regeneration proposals.}
\citet{csmc2026} propose CSMC, a reward-guided sampler for discrete diffusion that runs a Markov chain over \emph{clean} samples: proposals are formed by applying the forward corruption process and then the reverse denoiser, which is what makes the Metropolis--Hastings acceptance ratio tractable, and the chain targets the reward-guided distribution exactly. Their motivation for avoiding intermediate rewards, namely that rewards in scientific domains are not smooth enough to be reliably estimated on noisy states, is the same consideration that leads \gpa{} to score only completed sequences. CSMC therefore establishes that complete-sequence reward evaluation and corruption--regeneration moves are not by themselves distinctive of \gpa{}. The differences are in what is carried and how correctness is obtained: CSMC advances a single chain with an MH correction, whereas \gpa{} carries $10^3$--$10^4$ importance-weighted particles under an ESS-adaptive tilt, obtains its (idealized) correctness from the SMC weighting rather than from accept--reject, and returns the population itself as the design pool. We do not benchmark against CSMC here; it is the closest published method to \gpa{} on the clean-sample axis and the natural next comparison.

\paragraph{MCTS and tree-search diffusion.}
\dnacraft{} \citep{awasthi2026conditional} uses Monte-Carlo Tree Search on a DiMamba diffusion backbone: each node selects via UCB, expands $M=128$ children, rolls each leaf out to $t=0$ by conditional ancestral sampling, and updates a MinGap-Set memory of the best 64 designs. Its benchmark protocol, including MinGap, motif correlation, 3-mer correlation, and diversity, provides the basis for Table~\ref{tab:dnacraft}. The comparison to \gpa{} is not backbone-matched, since \dnacraft{} reports its strongest results with DiMamba and those checkpoints were not available for our experiments. The MDLM ablation reported by \dnacraft{} is therefore the closest available evidence for how much of their performance comes from the backbone itself. The algorithms also allocate computation differently: \dnacraft{} uses tree search as the main design procedure, while \gpa{} uses a population-level SMC sampler with generator-defined mutations. This leads to a different cost profile: \dnacraft{} spends compute on tree expansion and leaf rollouts, whereas \gpa{} spends compute on maintaining and mutating a large population before matched-budget selection. A further difference is what each method requires of the generator: \dnacraft{}'s tree search leaves the trained model fixed, but the framework depends on a \emph{class-conditioned} generator trained before search, whereas \gpa{} steers an unconditional prior and places all class information in the reward. Appendix~\ref{app:ucb_scaling} evaluates an optional \texttt{ucb\_stacked} variant that inserts UCB-style planning into the \gpa{} mutation step. This variant tests whether tree-search planning improves the motif and k-mer metrics where base \gpa{} is closest to \dnacraft{}.

\paragraph{Reward fine-tuning of biological sequence generators.}
\drakes{} \citep{drakes2024} backpropagates Gumbel-softmax rewards through the denoising trajectory of a pretrained MDLM. \ctrldna{} \citep{ctrldna2025} applies constrained PPO to a HyenaDNA backbone for cell-type-specific promoter design. These methods use the reward signal to update or align the generator for a given task. This can produce strong activity scores, but changing the oracle, cell type, or reward definition generally requires a new optimization run. This prior-anchored reward optimization view also has close analogues in RLHF-style KL-regularized learning \citep{ouyang2022rlhf}. \gpa{} instead keeps the generator fixed and uses the reward only at inference time through SMC reweighting and proposal modifications. The comparison to \ctrldna{} in \S\ref{sec:results:promoter} tests whether this frozen-generator strategy can approach or exceed several reward-fine-tuning metrics without policy optimization. 

\paragraph{Test-time gradient, edit guidance, and directed evolution.}
\ism{} \citep{vaishnav2022evolution,taskiran2024cell} and \ledidi{} \citep{schreiber2025programmatic} are single-sequence editors: \ism{} performs greedy in-silico mutagenesis, and \ledidi{} reparameterizes the input one-hot sequence through Gumbel-softmax and follows an oracle gradient. AdaLead \citep{adalead2020} extends greedy editing with rejection sampling against a fitness threshold, connecting this line to model-guided directed evolution. More broadly, in silico directed-evolution and neural-network-guided sequence design methods iteratively propose variants, score them with a learned model, and retain high-scoring candidates \citep{vaishnav2022evolution,taskiran2024cell,jiang2024rapid}. Bayesian optimization methods for biological sequence design, including LamBO-style approaches, also use learned surrogates to allocate expensive evaluations in sequence space \citep{stanton2022accelerating}. These methods are adjacent to \gpa{} in their use of learned rewards, but they do not directly target the same frozen-prior, reward-tilted sampling distribution.

Other test-time guidance methods provide per-step steering mechanisms. \textsc{NOS} \citep{nos2023} and \textsc{ProteinGuide} \citep{proteinguide2025} guide generation through hidden-state gradients or token-level rate modulation; TFG-Flow \citep{tfg2024} extends test-time gradient guidance to continuous flow models. For masked discrete diffusion, classifier-free or classifier guidance \citep{schiff2024simpleguide} and the discrete-state guidance derivation of \citet{nisonoff2024discreteguide} formalize per-step rate modulation. These methods provide a range of test-time guidance mechanisms, from single-sequence editing to per-step rate or hidden-state modulation. Many operate per trajectory instead of maintaining a population. In \S\ref{sec:results:ism}, we use a held-out cross-oracle evaluation to test whether gains under the optimization oracle transfer to an independent evaluator. In \gpa{}, optional gradient information enters as a proposal bias inside a population-scale SMC loop, applied to the full population at each step.

\paragraph{Annealed importance sampling and population annealing.}
The base \gpa{} sampler builds on annealed importance sampling and annealed SMC \citep{neal2001ais,delmoral2006smc,delmoral2012adaptive,naesseth2019elements}. The same algorithmic skeleton was developed independently in statistical physics under the name \emph{population annealing} for spin-glass Monte Carlo \citep{hukushima2003pa,machta2010pa,wang2015pa}. We use ``annealed SMC'' for the formal sampling view and ``population annealing'' for the population-as-output intuition. Adaptive SMC scheduling \citep{kviman2024} and waste-free SMC \citep{dau2022wastefree} are related refinements that could be combined with the present implementation.

The branch factor $K$ is related to proposal-selection ideas in auxiliary particle filters \citep{pittshephard1999} and to tournament selection in evolutionary computation \citep{blickle1995}. The pool-as-output view is closest in spirit to evolutionary algorithms, but the selection and reweighting steps are organized through an annealed-SMC target instead of a hand-designed evolutionary loop. The recent ``Global Annealing'' work is the closest neighbor by name \citep{globalannealing2025}, combining population annealing with generative-model-proposed global moves for spin-glass combinatorial optimization. \gpa{} differs in its application domain and target: the proposal comes from a frozen biological sequence generator, and the target is an oracle-tilted biological sequence distribution, distinct from the Ising or QUBO energies considered there. Population-based SMC steering has also been explored for language models \citep{lew2023llamppl,loula2025syntsmc}; \gpa{} applies the same broad inference-time sampling idea to biological sequence design with generator-defined mutation proposals.

\paragraph{Generative Flow Networks for biological sequence design.}
GFlowNets \citep{jain2022gflownetbio} train an amortized sampler whose marginal distribution is proportional to a reward, with diversity encouraged by the trajectory-balance objective. They share \gpa{}'s motivation of sampling high-reward sequences and not only optimizing a single best candidate. The main difference is where adaptation occurs: GFlowNets train a task-specific sampler against the reward, while \gpa{} uses a frozen pretrained generator and applies reward guidance at inference time. These approaches are not mutually exclusive; a trained GFlowNet could in principle serve as a proposal mechanism inside a population-based sampler.

\paragraph{Multi-objective biological sequence design.}
Multi-objective design has been studied with Pareto-guided continuous diffusion \citep{yao2024proud}, MCTS-guided discrete diffusion for therapeutic peptides \citep{tang2024peptune}, and multi-objective-guided discrete flow matching with hypercone filters \citep{tang2025mogdfm}. In \gpa{}, the off-target penalty $\mathrm{pw}$ is a linear scalarization with a Lagrangian interpretation for a relaxed off-target-constrained objective (Appendix~\ref{app:lagrangian}). Sweeping $\mathrm{pw}$ evaluates different points along the observed activity--specificity trade-off without retraining the generator. Other inference-time scaling methods for diffusion, including particle Gibbs sampling \citep{dang2025particlegibbs}, replica exchange \citep{he2025crepe}, drift-controlled SMC \citep{lee2025driftlite}, initial-particle alignment \citep{park2025psisampler}, and training-free reward alignment \citep{kim2025das}, are related directions in inference-time steering.

\paragraph{Generative backbones used in this paper.}
We evaluate \gpa{} with two generator classes. For enhancer benchmarks, we use MDLM \citep{sahoo2024mdlm}, a masked discrete-diffusion model with a partial-mask$\circ$denoise mutation proposal. For promoter design, we use HyenaDNA \citep{hyenadna2023}, an autoregressive sequence model with partial-context resampling. \dnacraft{} \citep{awasthi2026conditional} reports its strongest results on a Mamba-style discrete-diffusion backbone, DiMamba, and reports DiMamba-vs-MDLM ablations indicating that the backbone contributes to biological-fidelity metrics. We did not run \gpa{} on DiMamba because the corresponding code and pretrained checkpoints were not publicly available. Other sequence generators, including SEDD \citep{lou2024sedd, sarkar2024designing}, D3PM \citep{austin2021d3pm}, and large causal models such as \evo{} \citep{evo2024}, could be used if they expose an appropriate mutation or resampling interface, but those combinations are not evaluated here.



\clearpage
\section{Hyperparameters}\label{app:hyper}

Table~\ref{tab:hyper-rerd} lists the \gpa{} hyperparameters for the SMC-protocol comparison on Gosai HepG2 enhancers. Table~\ref{tab:hyper-ctrldna} lists the \gpa{} recipe from Table~\ref{tab:cell_results} used for the \ctrldna{} promoter comparison. Table~\ref{tab:hyper-dnacraft} lists the two \gpa{} recipe variants used for the \dnacraft{} enhancer comparison: the headline recipe from Table~\ref{tab:dnacraft} with a soft GC-centering term in the DPS update, and the same recipe without that. The effect of this GC-centering term is evaluated in Appendix~\ref{app:dnacraft_full}. The code to fully reproduce our results are available at \url{https://github.com/anirbansarkar-cs/gpa-paper-release}.

\begin{table}[h]
\caption{Hyperparameters for the SMC-protocol comparison on Gosai HepG2 enhancers (MDLM backbone, \drakes{} split-oracle activity head). The right-hand column is the configuration reported in the submitted version of this paper, retained here because its rows appear in Appendix Table~\ref{tab:submitted_config}.}
\label{tab:hyper-rerd}
\centering
\small
\begin{tabular}{lll}
\toprule
Parameter & Table~\ref{tab:results} recipe & submitted-version recipe \\
\midrule
$N$ (population) & 5{,}000 & 5{,}000 \\
$\alpha$ (ESS threshold) & 0.5 & 0.5 \\
$\beta_*$ (target inverse temperature) & 3, 10, 15 & 25 or 50 \\
$T_{\max}$ (max steps) & 30 & 30 \\
$\mathrm{nf}$ (mask fraction) & 0.10 & 0.10 \\
$K$ (branch factor) & 8 & 1 \\
$\lambda$ (diversity weight) & 1 & 0 \\
$\mathrm{pw}$ (off-target penalty) & 0 (single-cell task) & 0 \\
DPS gradient strength $\eta$ & 3{,}000 & 3{,}000 \\
GC-centering & none & none \\
GC filter & none & $[0.45, 0.55]$ \\
\textbf{Initialization} & \textbf{uniform random} & \textbf{natural seed pool, top-$k$} \\
\textbf{Selection pool} & \textbf{terminal population} & \textbf{run archive} \\
Selection rule & top 640 by composite & top 640 by composite \\
\bottomrule
\end{tabular}
\end{table}

\begin{table}[h]
\caption{Hyperparameters for the \ctrldna{} promoter comparison (Reddy promoters, HyenaDNA backbone, gReLU MSE oracles).}
\label{tab:hyper-ctrldna}
\centering
\small
\begin{tabular}{ll}
\toprule
Parameter & Table~\ref{tab:cell_results} \gpa{} recipe \\
\midrule
$N$ (population) & 5{,}000 \\
$\alpha$ (ESS threshold) & 0.5 \\
$\beta_*$ (target inverse temperature) & 100 \\
$T_{\max}$ (max steps) & 60 \\
$\mathrm{nf}$ (mask fraction) & 0.05 \\
$K$ (branch factor) & 8 \\
$\mathrm{pw}$ (off-target penalty weight) & 0.35 \\
$\lambda$ (population-conformity penalty) & 1.0 \\
\bottomrule
\end{tabular}
\end{table}

\begin{table}[h]
\caption{Hyperparameters for the \dnacraft{} enhancer comparison (Gosai 50/50 split, top-64 selection by greedy pool-composite rule). Table~\ref{tab:dnacraft} \gpa{} recipe has a soft GC-centering term with target $\mathrm{gct}=0.60$ inside the DPS update; the other recipe is same except the GC-centering term.}
\label{tab:hyper-dnacraft}
\centering
\small
\begin{tabular}{lll}
\toprule
Parameter & Table~\ref{tab:dnacraft} \gpa{} without GC-centering  & Table~\ref{tab:dnacraft} \gpa{} \\
\midrule
$N$ (population) & 5{,}000 & 5{,}000 \\
$\beta_*$ (target inverse temperature) & 25 & 25 \\
$\mathrm{pw}$ (off-target penalty weight) & 0.30 & 0.30 \\
DPS & on & on \\
GC-centering target $\mathrm{gct}$ & --- & 0.60 \\
$K$ (branch factor) & 8 & 8 \\
\bottomrule
\end{tabular}
\end{table}



\clearpage
\section{DNA-CRAFT ablation for GC penalty}\label{app:dnacraft_full}

The headline \gpa{} column in Table~\ref{tab:dnacraft} uses a soft GC-centering term inside the DPS update. This section compares that recipe to an otherwise matched variant without the GC-centering term, under the same \dnacraft{} matched-output-budget protocol: \texttt{by\_pool\_composite} top-64 selection from a 5{,}000-sequence final pool, with 3 independent runs for each variant. Both variants use the MDLM backbone and run in approximately $3.6$ min/seed on a single H100 without MCTS-style planning. The comparison isolates the effect of the GC-centering term while holding $K$, $\beta_*$, $\mathrm{pw}$, $N$, and DPS fixed.

\paragraph{Recipe decomposition.}
Each component below maps to a specific knob in the \gpa{} algorithm of \S\ref{sec:method}:
\begin{itemize}
\item \texttt{dps}: enables the Gumbel-softmax oracle-gradient proposal with strength $\eta=3000$ (\S\ref{sec:method:ext}). This gradient-biased proposal is shared by both recipes, so the ablation does not test DPS itself.
\item \texttt{pw030}: sets the off-target penalty weight $\mathrm{pw}=0.30$ in the linear fitness of Eq.~\ref{eq:fitness}. The same value is used in the DPS objective.
\item \texttt{b25}: sets the SMC tilt ceiling $\beta_*=25$. Both variants use this value.
\item \texttt{gct060}: adds the soft GC-centering term used only in the headline recipe. The term is
\[
    -w\,(g(x)-0.60)^2,
\]
where $g(x)=\overline{P(C)+P(G)}$ is the per-position soft-onehot GC fraction and $w=10$. This term is included in the differentiable DPS objective; it is not a hard accept/reject filter.
\end{itemize}
Both variants additionally use branch factor $K=8$ and population size $N=5{,}000$. Because $K>1$ changes the proposal distribution (Prop.~\ref{prop:K-app}), both recipes should be interpreted as using the same $K$-branch proposal modification; the contrast below isolates the GC-centering term.

\begin{table}[h]
\caption{\dnacraft{} benchmark with the \gpa{} alternate recipe (\texttt{dps\_pw030\_b25}; no GC-centering term), reported alongside the headline \gpa{} recipe. Both \gpa{} columns use \texttt{by\_pool\_composite} top-64 selection from the final pool. Values are means over 3 runs; standard deviations are omitted here for readability. Small differences between the two \gpa{} variants should therefore be interpreted as descriptive rather than statistically resolved. Baselines are taken from \citet{awasthi2026conditional}.}
\label{tab:dnacraft_full_eval}
\centering
\scriptsize

\setlength{\tabcolsep}{4pt}

\begin{tabular}{
    ll
    *{8}{c}
    >{\centering\arraybackslash}m{1.3cm}
    >{\centering\arraybackslash}m{1.0cm}
}
\toprule
Cell & Metric & SMC & CG & TDS & DRAKES & D3 & Ledidi &
Ctrl-DNA & DNA-CRAFT &
\shortstack[c]{\gpa{},\\no GC} &
\gpa{} \\
\midrule

\multirow{4}{*}{HepG2}
 & MinGap
 & 1.61 & $-$0.23 & 0.40 & $-$1.40 & 0.05 & 5.77
 & \textbf{7.79} & 4.35 & 6.87 & 6.91 \\

 & Motif
 & 0.55 & 0.86 & 0.40 & 0.06 & 0.87 & 0.58
 & 0.63 & \textbf{0.92} & 0.90 & \textbf{0.92} \\

 & 3-mer
 & 0.81 & 0.97 & 0.74 & $-$0.36 & \textbf{0.98} & 0.76
 & 0.49 & \textbf{0.98} & 0.95 & 0.95 \\

 & Diversity
 & 0.83 & \textbf{1.98} & 0.96 & 1.86 & \textbf{1.98}
 & \textbf{1.98} & 1.90 & \textbf{1.98} & 1.81 & 1.86 \\

\midrule

\multirow{4}{*}{K562}
 & MinGap
 & 4.12 & 0.00 & 1.62 & $-$0.20 & 0.18 & 7.66
 & \textbf{9.07} & 5.69 & 8.18 & 8.13 \\

 & Motif
 & 0.45 & 0.85 & 0.51 & 0.14 & 0.86 & 0.65
 & 0.63 & 0.93 & 0.93 & \textbf{0.94} \\

 & 3-mer
 & 0.66 & 0.94 & 0.65 & $-$0.35 & 0.96 & 0.69
 & 0.41 & \textbf{0.98} & 0.92 & 0.95 \\

 & Diversity
 & 0.31 & \textbf{1.98} & 0.64 & 1.96 & \textbf{1.98}
 & \textbf{1.98} & 1.90 & \textbf{1.98} & 1.56 & 1.83 \\

\midrule

\multirow{4}{*}{SK-N-SH}
 & MinGap
 & 0.56 & $-$0.28 & 0.19 & 0.09 & $-$0.01 & 3.03
 & 3.72 & 3.23 & \textbf{5.07} & 4.98 \\

 & Motif
 & 0.52 & 0.86 & 0.48 & 0.23 & 0.84 & 0.38
 & 0.48 & 0.88 & 0.89 & \textbf{0.92} \\

 & 3-mer
 & 0.78 & 0.95 & 0.72 & $-$0.38 & 0.93 & 0.37
 & 0.20 & \textbf{0.97} & 0.87 & 0.94 \\

 & Diversity
 & 1.27 & \textbf{1.98} & 0.92 & 1.83 & 1.97
 & \textbf{1.98} & 1.86 & \textbf{1.98} & 1.59 & 1.86 \\

\bottomrule
\end{tabular}
\end{table}

Because both recipes use the same DPS setting, this comparison should be read as an ablation of the GC-centering term within the gradient-biased proposal, not as a comparison of gradient-guided versus non-gradient-guided sampling. The two \gpa{} variants give similar MinGap values across the three cell types: the no-GC variant is slightly higher on K562 and SK-N-SH ($+0.05$ and $+0.09$), while the GC-centered recipe is slightly higher on HepG2 ($+0.04$). The larger differences are in diversity and fidelity metrics. The GC-centered recipe improves diversity in all three cell types ($+0.05$, $+0.27$, and $+0.27$), improves motif correlation in all three cell types ($+0.02$, $+0.01$, and $+0.03$), and improves 3-mer correlation in K562 and SK-N-SH ($+0.03$ and $+0.07$). We therefore use the GC-centered recipe as the headline result; the no-GC variant is included to isolate the effect of the GC-centering term.

Several baselines report Diversity $=1.98$ across cell types, near the apparent saturation point of the \dnacraft{} diversity metric. Both \gpa{} variants remain below this ceiling, with the GC-centering term partially closing the gap. DNA-CRAFT also retains a consistent 3-mer Pearson advantage over \gpa{} across all three cell types ($0.98$ vs.\ $0.95$ in HepG2, $0.98$ vs.\ $0.95$ in K562, and $0.97$ vs.\ $0.94$ in SK-N-SH). Conversely, \gpa{} matches or exceeds DNA-CRAFT on motif correlation and improves MinGap relative to DNA-CRAFT in all three cell types. Ctrl-DNA achieves the highest MinGap on HepG2 and K562, exceeding \gpa{} by $0.88$ and $0.94$, respectively, while \gpa{} is higher on SK-N-SH. This is consistent with the broader activity--fidelity trade-off in Table~\ref{tab:dnacraft}: reward-fine-tuned methods can reach higher activity in some cells, whereas \gpa{} preserves stronger motif and 3-mer fidelity than Ctrl-DNA under the matched-output protocol.

Both \gpa{} variants run at approximately $3.6$ min/seed on a single H100 without MCTS-style tree expansion or per-task policy optimization. Matched wall-times for \dnacraft{} are not available because the DiMamba checkpoints and code were not publicly released.

One possible explanation for the GC-centering effect is that the term discourages the DPS update from moving the soft sequence representation toward narrow GC-biased regions. This interpretation is consistent with the observed diversity increase, but the ablation does not isolate all possible sequence-level effects of the term.

\paragraph{Backbone caveat.}
As noted in \S\ref{sec:results}, the \dnacraft{} values in Table~\ref{tab:dnacraft} were reported using a Mamba-style discrete-diffusion backbone, DiMamba, whose code and pretrained checkpoints were not publicly available for our experiments. \dnacraft{} also reports DiMamba-vs-MDLM ablations indicating that the backbone contributes to biological-fidelity metrics. Our \gpa{} results use the publicly available MDLM backbone of \citet{sahoo2024mdlm}. The comparison should therefore be read with this backbone mismatch in mind, and not as a fully controlled comparison of the search algorithms alone.



\clearpage
\paragraph{Off-target penalty sweep.}
Table~\ref{tab:pw_sweep} sweeps the off-target penalty weight $\mathrm{pw}$ on the HepG2 \dnacraft{} evaluation protocol over 3 seeds, holding the rest of the recipe fixed. MinGap here is on-target minus the best off-target predicted activity, so it measures specificity directly. Raising $\mathrm{pw}$ roughly doubles specificity while motif correlation, 3-mer correlation and diversity are flat to slightly improving, so on this benchmark there is no specificity--fidelity trade-off; the trade-off in this paper is between activity and fidelity, controlled by $\beta_*$, not between specificity and fidelity. Gains flatten after $\mathrm{pw}=0.30$, which is the setting used in Table~\ref{tab:dnacraft}. We did not test beyond $0.60$ on this benchmark and present this as a benchmark-specific result rather than a general claim that specificity is cost-free.

\begin{table}[h]
\caption{\textbf{Off-target penalty sweep}, HepG2, \dnacraft{} evaluation protocol, 3 seeds. The $\mathrm{pw}=0.30$ row is the Table~\ref{tab:dnacraft} setting; the other three points were run with an otherwise identical recipe.}
\label{tab:pw_sweep}
\centering
\small
\begin{tabular}{ccccc}
\toprule
$\mathrm{pw}$ & MinGap $\uparrow$ & Motif-Spearman $\uparrow$ & 3-mer Corr $\uparrow$ & Diversity (bits) $\uparrow$ \\
\midrule
0.00 & 3.58 & 0.879 & 0.948 & 1.825 \\
0.15 & 4.88 & 0.900 & 0.950 & 1.858 \\
0.30 & 6.93 & 0.915 & 0.949 & 1.848 \\
0.60 & 7.29 & 0.918 & 0.979 & 1.889 \\
\bottomrule
\end{tabular}
\end{table}

\section{DNA-CRAFT $K$ and $i$ scaling sweeps (UCB-MCTS variant)}\label{app:ucb_scaling}

\paragraph{Motivation.}
\dnacraft{} uses Monte-Carlo Tree Search (MCTS) on a DiMamba diffusion backbone and reports strong motif and 3-mer fidelity on the Gosai enhancer benchmark. Standard \gpa{} already includes a depth-1 proposal-selection step through the $K$-branch operator: draw $K$ candidate mutations and keep the highest-reward proposal. The \texttt{ucb\_stacked} variant tests whether adding deeper UCB-style planning inside each \gpa{} mutation step improves motif or k-mer metrics where the standard recipe lags \dnacraft{} in Appendix~\ref{app:dnacraft_full}.

\paragraph{The \texttt{ucb\_stacked} mutation kernel.}
At each SMC mutation step, each particle $x_t^{(j)}$ becomes the root of an independent Monte Carlo tree. We run $i$ MCTS iterations on that tree. Each iteration follows the standard UCT loop \citep{kocsis2006uct}: select a leaf using UCB1, expand it with $K$ candidate children, score the children, and back-propagate the observed rewards.

The selection rule is
\begin{equation}\label{eq:ucb1}
    \mathrm{UCB1}(a)
    =
    \bar{Q}(a)
    +
    c\sqrt{\frac{\ln n(v)}{n(a)}},
\end{equation}
where $\bar{Q}(a)\in[0,1]$ is the range-normalized mean reward backed up through child $a$, $n(a)$ is the visit count of child $a$, $n(v)$ is the visit count of the parent node, and $c=\sqrt{2}$ is the exploration constant \citep{auer2002ucb,kocsis2006uct}. Unvisited children are selected first by convention. Expansion uses the same proposal operator as the standard \gpa{} recipe: partial-mask$\circ$denoise with DPS and branch factor $K$. We bound the tree depth at $d=2$, so the planner looks at most two mutation steps ahead. After $i$ iterations, the mutated state for particle $x_t^{(j)}$ is the highest-reward leaf in that tree. The outer SMC loop then continues with reweighting, resampling, and mutation as in Algorithm~\ref{alg:dpa}.

\paragraph{Relation to \dnacraft{}.}
The \texttt{ucb\_stacked} variant uses the same broad MCTS ingredients as \dnacraft{}: UCB selection, child expansion, reward evaluation, and reward back-propagation. The algorithms differ in how the tree search is used. In \dnacraft{}, the tree search is the full design procedure: it uses $N_{\mathrm{iter}}=64$ MCTS iterations, expands $M=128$ children per expansion, performs full leaf-to-clean rollouts, and returns a MinGap-Set archive of $N_{\max}=64$ designs. In \texttt{ucb\_stacked}, many small trees are run, one per particle and per SMC mutation step, and each tree defines only a local mutation proposal. The final output remains the SMC population. The name \texttt{ucb\_stacked} refers to this layering: UCB-style planning is stacked on top of the $K$-branch+DPS proposal inside the SMC mutation step.

\paragraph{Cost and sweep design.}
Each \texttt{ucb\_stacked} mutation step evaluates approximately $iK$ scored nodes per particle, compared with $K$ proposals in the standard $K$-branch mutation step. At $K=8,i=18$, this is up to 145 total nodes per particle per mutation step including the root. The variant remains substantially more expensive than the standard \gpa{} recipe: $K=8,i=12$ takes $31.35$ min/seed, approximately $8.7\times$ the $3.6$ min/seed standard non-MCTS recipe used in Table~\ref{tab:dnacraft}; $K=8,i=18$ takes $32.26$ min/seed, approximately $9.0\times$ the standard recipe.

We evaluate two K562 sweeps under the matched-output-budget protocol of Table~\ref{tab:dnacraft}: top-64 selection by \texttt{by\_pool\_composite} from the final pool, with tree depth fixed at $d=2$. The $i$-axis sweep fixes $K=8$ and varies $i$. The $K$-axis sweep fixes $i=12$ and varies $K$. Wall-time is reported per seed on a single H100. The pilot anchor $K=8,i=12$ uses 5 seeds; larger settings use 2 seeds.

\begin{table}[h]
\caption{\dnacraft{} $i$-axis sweep for the \texttt{ucb\_stacked} variant (K562, $K=8$, $d=2$). Results use \texttt{by\_pool\_composite} top-64 selection from the final pool. Values are mean(std) across $n$ seeds.}
\label{tab:ucb_i_sweep}
\centering
\small
\begin{tabular}{rrrrrrr}
\toprule
$i$ & $n$ & wall (min) & MinGap & Motif & 3-mer & Diversity \\
\midrule
12 & 5 & 31.35 (3.62) & $+$8.066 (0.063) & 0.940 (0.004) & 0.945 (0.023) & 1.903 (0.022) \\
18 & 5 & 32.26 (0.62) & $+$8.115 (0.013) & 0.942 (0.003) & 0.961 (0.003) & 1.926 (0.027) \\
24 & 2 & 37.07 (4.08) & $+$8.153 (0.075) & 0.940 (0.002) & 0.968 (0.003) & 1.941 (0.012) \\
36 & 2 & 46.60 (3.23) & $+$8.015 (0.001) & 0.941 (0.003) & 0.965 (0.002) & 1.937 (0.014) \\
\bottomrule
\end{tabular}
\end{table}

\begin{table}[h]
\caption{\dnacraft{} $K$-axis sweep for the \texttt{ucb\_stacked} variant (K562, $i=12$, $d=2$). Results use \texttt{by\_pool\_composite} top-64 selection from the final pool. Values are mean(std) across $n$ seeds. The displayed $0.000$ standard deviation for one motif row reflects rounding at the shown precision.}
\label{tab:ucb_K_sweep}
\centering
\small
\begin{tabular}{rrrrrrr}
\toprule
$K$ & $n$ & wall (min) & MinGap & Motif & 3-mer & Diversity \\
\midrule
 8 & 5 & 31.35 (3.62) & $+$8.066 (0.063) & 0.940 (0.004) & 0.945 (0.023) & 1.903 (0.022) \\
16 & 2 & 49.39 (6.64) & $+$8.124 (0.108) & 0.939 (0.002) & 0.959 (0.008) & 1.898 (0.043) \\
24 & 2 & 69.00 (13.13) & $+$8.070 (0.016) & 0.942 (0.004) & 0.953 (0.007) & 1.935 (0.008) \\
32 & 2 & 77.40 (4.31) & $+$8.022 (0.103) & 0.936 (0.000) & 0.953 (0.002) & 1.907 (0.045) \\
\bottomrule
\end{tabular}
\end{table}

For reference, the standard non-MCTS \gpa{} recipe on K562 reaches MinGap $=8.13$, Motif $=0.94$, 3-mer $=0.95$, and Diversity $=1.83$ at approximately $3.6$ min/seed (Appendix~\ref{app:dnacraft_full}). The \texttt{ucb\_stacked} variant should therefore be read as a planning-augmented alternative with substantially higher wall-time.

The $i$-axis sweep shows that tree-search planning mainly affects the metrics where the standard recipe has the largest remaining gaps to \dnacraft{}. From $i=12$ to $i=24$, 3-mer Pearson increases from $0.945$ to $0.968$, and Diversity increases from $1.903$ to $1.941$. MinGap remains in a narrow range ($8.02$--$8.15$), and Motif remains near $0.94$. Increasing to $i=36$ does not produce further improvement. Thus, deeper planning partially closes the 3-mer and diversity gaps, but does not materially change MinGap or Motif under this protocol.

The $K$-axis sweep shows no clear benefit from expanding beyond $K=16$ in this setting. $K=16$ gives the highest 3-mer Pearson in the sweep ($0.959$) and a MinGap comparable to the other settings, but larger values of $K$ increase wall-time and do not give monotone improvements. We therefore keep $K=8$ as the default headline setting and treat larger $K$ as a higher-cost option that may be useful only when the additional 3-mer or diversity gain is worth the compute.

These results do not rule out benefits from tree-search planning in other settings, but they do not justify using \texttt{ucb\_stacked} as the main recipe here. The standard \gpa{} recipe is therefore used for the headline \dnacraft{} comparison, and \texttt{ucb\_stacked} is reported as an optional higher-cost variant.


\clearpage
\section{Population-size ($N$) ablation}\label{app:n_sweep}

The headline \gpa{} numbers in Table~\ref{tab:dnacraft} use a population of $N=5{,}000$ sequences. In the idealized SMC setting, empirical averages converge to the reward-tilted target at rate $\mathcal{O}(1/\sqrt{N})$ (Theorem~\ref{thm:smc-app}). In the design setting, $N$ also controls the size of the candidate pool available for post-hoc matched-budget selection. We therefore test how performance changes as the population size increases, holding the standard \gpa{} recipe and the \texttt{by\_pool\_composite} top-64 selection rule fixed. We sweep $N\in\{128,500,1000,2500,5000,10000,20000\}$ across all three cell types of the \dnacraft{} enhancer benchmark, with 5 SMC seeds per $(N,\mathrm{cell})$ pair. This sweep spans approximately $2.2$ orders of magnitude in population size.

\begin{table}[h]
\caption{Population-size ablation on the \dnacraft{} enhancer benchmark. All runs use the standard \gpa{} recipe  from Table~\ref{tab:dnacraft} without MCTS and the \texttt{by\_pool\_composite} top-64 selection rule. Values are mean(std) over 5 SMC seeds. Increasing $N$ generally improves the matched-budget design metrics, with diminishing gains beyond the headline $N=5{,}000$ setting.}
\label{tab:n_sweep}
\centering
\small
\begin{tabular}{rrrrr}
\toprule
$N$ & MinGap $\uparrow$ & Motif $\uparrow$ & 3-mer $\uparrow$ & Diversity $\uparrow$ \\
\midrule
\multicolumn{5}{l}{\emph{HepG2}} \\
   128 & 6.052 (0.087) & 0.829 (0.036) & 0.757 (0.084) & 1.415 (0.101) \\
   500 & 6.559 (0.153) & 0.884 (0.022) & 0.843 (0.070) & 1.600 (0.167) \\
 1{,}000 & 6.677 (0.130) & 0.895 (0.008) & 0.923 (0.021) & 1.725 (0.104) \\
 2{,}500 & 6.788 (0.129) & 0.912 (0.005) & 0.938 (0.024) & 1.845 (0.029) \\
 5{,}000 & 6.962 (0.076) & 0.915 (0.006) & 0.952 (0.013) & 1.870 (0.056) \\
10{,}000 & 7.013 (0.189) & 0.920 (0.003) & 0.968 (0.005) & 1.908 (0.014) \\
20{,}000 & \textbf{7.081} (0.149) & \textbf{0.928} (0.006) & \textbf{0.972} (0.004) & \textbf{1.912} (0.020) \\
\midrule
\multicolumn{5}{l}{\emph{K562}} \\
   128 & 7.236 (0.160) & 0.871 (0.012) & 0.774 (0.104) & 1.515 (0.120) \\
   500 & 7.709 (0.175) & 0.915 (0.011) & 0.863 (0.044) & 1.677 (0.129) \\
 1{,}000 & 7.968 (0.083) & 0.933 (0.008) & 0.912 (0.106) & 1.813 (0.070) \\
 2{,}500 & 7.995 (0.082) & 0.939 (0.005) & 0.951 (0.017) & 1.821 (0.065) \\
 5{,}000 & 8.193 (0.086) & 0.942 (0.005) & 0.960 (0.010) & 1.893 (0.042) \\
10{,}000 & 8.230 (0.118) & 0.946 (0.004) & 0.965 (0.007) & 1.919 (0.014) \\
20{,}000 & \textbf{8.313} (0.060) & \textbf{0.952} (0.004) & \textbf{0.977} (0.005) & \textbf{1.936} (0.021) \\
\midrule
\multicolumn{5}{l}{\emph{SK-N-SH}} \\
   128 & 2.230 (0.347) & 0.807 (0.028) & 0.672 (0.081) & 1.384 (0.067) \\
   500 & 4.149 (0.470) & 0.887 (0.011) & 0.844 (0.068) & 1.588 (0.128) \\
 1{,}000 & 4.388 (0.282) & 0.899 (0.009) & 0.901 (0.021) & 1.783 (0.049) \\
 2{,}500 & 4.841 (0.062) & 0.908 (0.010) & 0.923 (0.015) & 1.852 (0.017) \\
 5{,}000 & 4.980 (0.079) & 0.919 (0.004) & 0.937 (0.007) & 1.867 (0.042) \\
10{,}000 & 5.054 (0.077) & 0.918 (0.006) & 0.934 (0.022) & 1.892 (0.028) \\
20{,}000 & \textbf{5.209} (0.037) & \textbf{0.926} (0.003) & \textbf{0.946} (0.011) & \textbf{1.917} (0.028) \\
\bottomrule
\end{tabular}
\end{table}

Across the full range from $N=128$ to $N=20{,}000$, all three cell types show large improvements in the matched-budget metrics. MinGap increases by $+1.03$ in HepG2, $+1.08$ in K562, and $+2.98$ in SK-N-SH. Motif correlation increases by $+0.10$ to $+0.12$, 3-mer correlation by $+0.20$ to $+0.27$, and diversity by $+0.42$ to $+0.53$. These gains support the population-as-budget view: larger SMC populations provide more candidate sequences for the fixed top-64 selection rule. The SK-N-SH effect is largest: it starts from the lowest MinGap at $N=128$ and continues to improve through $N=20{,}000$, indicating that harder cell-type tasks can benefit more from larger populations.

The relevant trend is overall improvement with increasing population size and diminishing returns at larger $N$. Some adjacent-$N$ values fluctuate within run-to-run variation, especially on smaller-effect metrics; for example, SK-N-SH Motif and 3-mer decrease slightly from $N=5{,}000$ to $N=10{,}000$. This ablation should also not be read as a direct empirical verification of the $\mathcal{O}(1/\sqrt{N})$ SMC rate, since the reported quantities include top-64 post-hoc selection and nonlinear pool-level metrics.

The headline $N=5{,}000$ setting is a runtime/benefit compromise. Increasing from $N=5{,}000$ to $N=20{,}000$ improves every metric in every cell type, but the gains are modest relative to the $4\times$ increase in population size: averaged across cells, approximately $+0.22$ MinGap, $+0.010$ Motif, $+0.015$ 3-mer, and $+0.045$ diversity. At the standard runtime of approximately $3.6$ min/seed for a 5{,}000-sequence pool, the headline setting corresponds to roughly $0.043$ sec per generated candidate before matched-budget selection. Wall-time scales approximately linearly with $N$ at fixed $K$, $\beta_*$, and number of SMC steps, so $N=20{,}000$ would require roughly $14$--$15$ min/seed under the same recipe. We therefore use $N=5{,}000$ as the headline operating point for Table~\ref{tab:dnacraft}; practitioners with a larger wall-time budget can use larger populations for additional gains.

Population scaling improves \gpa{} but does not remove all differences to the strongest task-aligned baselines. On K562, where \ctrldna{} reaches MinGap $=9.07$ in Table~\ref{tab:dnacraft}, the $N=20{,}000$ \gpa{} setting reaches $8.31$. On SK-N-SH, where \ctrldna{} reports MinGap $=3.72$, \gpa{} already exceeds that value at $N=5{,}000$. Even the smallest HepG2 setting, $N=128$, reaches MinGap $=6.05$, above the Ledidi ($5.77$) and \dnacraft{} ($4.35$) reference values in Table~\ref{tab:dnacraft}. These comparisons are descriptive because the methods differ in optimization procedure, backbone, and compute budget, but they show where population scaling changes the benchmark picture.

All runs in this ablation use the same standard \gpa{} recipe as Table~\ref{tab:dnacraft} ($K=8$, DPS, GC-centering term, no MCTS, MDLM backbone); only the SMC population size $N$ is varied. The $N=5{,}000$ rows here use a 5-seed sweep, while Table~\ref{tab:dnacraft} and Appendix~\ref{app:dnacraft_full} report separate 3-seed runs; small differences between the corresponding rows reflect different seed sets and are within the run-to-run variation reported here.


\clearpage
\section{Using an encoder-only AlphaGenome fine-tuned model as a held-out oracle}\label{app:ag_oracle}

For the held-out cross-oracle experiments in \S\ref{sec:results:ism}, we use an encoder-only AlphaGenome model fine-tuned for MPRA activity prediction. The model attaches a prediction head to the AlphaGenome encoder and is fine-tuned for the K562 LentiMPRA task. We use it only as an independent evaluation oracle; it is never used for \gpa{} sampling, temperature selection, proposal scoring, or post hoc selection.

This oracle is used only for evaluation in the cross-oracle experiments. The optimization oracle is LegNet K562, whereas the AlphaGenome-derived model is held out from the optimization loop. Both LegNet and the AlphaGenome-derived oracle are learned sequence-to-function models trained on MPRA-style data. Cross-oracle agreement therefore measures consistency between independently trained predictors and does not constitute wet-lab validation. The advantage over single-oracle reporting is that sequence features exploited by only one model are less likely to transfer to the held-out evaluator.


\clearpage
\section{\gpa{}-vs-\ism{}/\ledidi{} runtime comparison}\label{app:ism_full}

Table~\ref{tab:ism_runtime} reports wall-time for producing a 5{,}000-sequence K562 enhancer pool on a single H100, averaged across the random and natural seed pools used in \S\ref{sec:results:ism}. The comparison is matched by output volume and hardware; output quality on this task is reported in \S\ref{sec:results:ism}, and this appendix addresses runtime only. \gpa{} propagates the full population through the SMC loop, with particles processed in GPU-memory chunks using \texttt{mutation\_batch\_size=128}. \ism{} consists of 5{,}000 independent greedy trajectories of 115 sequential edit steps each, with each step scoring candidate single-nucleotide edits before selecting the next edit. \ledidi{} processes the 5{,}000 seeds in chunks of 128 through its Gumbel-softmax optimization under the settings used in \S\ref{sec:results:ism}.
Under these settings, \gpa{} is approximately $3.4\times$ faster than \ledidi{} and $9.3\times$ faster than \ism{} for producing the same number of candidate sequences.

\begin{table}[h]
\caption{Runtime comparison for producing a 5{,}000-sequence K562 enhancer pool on a single H100. Wall-times are averaged across the random and natural seed pools from \S\ref{sec:results:ism}. Speedup is computed as $\mathrm{wall}_{\text{baseline}}/\mathrm{wall}_{\gpa{}}$.}
\label{tab:ism_runtime}
\centering
\small
\begin{tabular}{lllr}
\toprule
Method & Wall (5K pool) & Parallelism & Relative wall-time \\
\midrule
\textbf{\gpa{}} & \textbf{$\sim\!11.6$ min} & population SMC, batched particles & $1.0\times$ \\
\ledidi{}       & $\sim\!40$ min     & 39 chunks $\times$ 128 seeds; \textbf{1000} gradient steps & $\sim\!3.4\times$ slower \\
\ism{}          & $\sim\!107.5$ min  & 5{,}000 greedy trajectories; 115 edit steps & $\sim\!9.3\times$ slower \\
\bottomrule
\end{tabular}
\end{table}


\clearpage
\section{DPS gradient ablation for specificity}\label{app:dps_ablation}

We evaluate the contribution of the optional DPS gradient proposal on the Gosai HepG2 enhancer task using the MDLM backbone and the \drakes{} split-oracle activity head. This ablation uses the same general setup as \S\ref{sec:results:smc}, but with a higher target temperature $\beta_*=100$ and mask fraction $\mathrm{nf}=0.05$ to test the proposal bias under stronger reward pressure. The headline \gpa{} recipe in Table~\ref{tab:results} uses $\beta_*=25$ with DPS as part of the standard configuration; this ablation isolates the contribution of DPS in a higher-pressure regime. We compare the base \gpa{} proposal against \gpa{} with DPS, both without and with the off-target penalty $\mathrm{pw}=0.35$. The latter setting tests whether DPS also helps when the reward includes a specificity term. Specificity is computed here as 
$$
\boxed{\ \text{Specificity}(x)=r_{\mathrm{eval}}^{\mathrm{HepG2}}(x)-\max\big(r_{\mathrm{eval}}^{\mathrm{K562}}(x),\ r_{\mathrm{eval}}^{\mathrm{SKNSH}}(x)\big)\ }
$$

\begin{table}[h]
\caption{DPS gradient ablation on the Gosai HepG2 enhancer task using the MDLM backbone and \drakes{} split-oracle activity head. The ``Mean'' track uses the target-activity reward alone. The ``Spec'' track includes the off-target penalty $\mathrm{pw}=0.35$. Values are mean $\pm$ std. over 3 random seeds;}
\label{tab:dps_ablation}
\centering
\small
\begin{tabular}{llrrr}
\toprule
Track & Metric & \gpa{} only & \gpa{} + DPS & $\Delta$ DPS \\
\midrule
Mean & $H_{\mathrm{eval}}$ & $8.73\pm 0.50$ & $\mathbf{10.06\pm 0.19}$ & $+1.33$ \\
Mean & Specificity & $1.58\pm 0.31$ & $3.06\pm 0.55$ & $+1.48$ \\
Spec & $H_{\mathrm{eval}}$ & $8.28\pm 0.12$ & $9.35\pm 0.20$ & $+1.07$ \\
Spec & Specificity & $6.11\pm 1.45$ & $\mathbf{7.61\pm 0.25}$ & $+1.50$ \\
\bottomrule
\end{tabular}
\end{table}

DPS improves both evaluated quantities in this ablation. Across the mean-activity and specificity tracks, DPS adds roughly one point of held-out activity and approximately $1.5$ specificity points. The specificity gain is similar with and without the explicit off-target penalty ($+1.48$ and $+1.50$), suggesting that DPS contributes more than a simple rescaling of the linear specificity objective. A plausible interpretation is that the gradient-biased proposal helps move particles along locally high-specificity directions of the oracle landscape, although this ablation does not isolate that mechanism directly. Because DPS is not part of the base SMC target and requires differentiable oracle access, the non-DPS setting remains the appropriate reference for black-box or API-only oracles.



\clearpage
\section{Gosai HepG2: full $\beta_*$ ladder, component decomposition, and the submitted configuration}\label{app:gosai_full}

\paragraph{Full $\beta_*$ ladder.} Table~\ref{tab:beta_ladder} gives the complete ladder behind the \gpa{} rows of Table~\ref{tab:results}. All rows share one configuration ($K=8$, $\lambda=1$, DPS, $\mathrm{pw}=0$, no GC-centering, uniform random initialization) and differ only in the target temperature $\beta_*$; each is the top 640 of a $5{,}000$-particle terminal population under the Table~\ref{tab:results} composite rule, over 3 seeds. The ladder is monotone in predicted activity and, in the opposite direction, in marginal-statistic fidelity. Note that the seed-to-seed spread widens in the middle of the ladder ($\beta_*=5$ and $10$), where particles are least concentrated.

\begin{table}[h]
\caption{\textbf{Full $\beta_*$ ladder on Gosai HepG2}, top-640 of 5{,}000, 3 seeds, mean\,(std).}
\label{tab:beta_ladder}
\centering
\small
\begin{tabular}{cccccc}
\toprule
$\beta_*$ & Pred-Activity $\uparrow$ & ATAC-Acc $\uparrow$ (\%) & 3-mer Corr $\uparrow$ & JASPAR Corr $\uparrow$ & App-Log-Lik $\uparrow$ \\
\midrule
1 & 4.97\,(0.20) & 83.4\,(1.1) & 0.976\,(0.003) & 0.930\,(0.003) & $-$280.1\,(0.8) \\
2 & 5.73\,(0.08) & 91.9\,(0.9) & 0.960\,(0.011) & 0.915\,(0.005) & $-$279.0\,(0.3) \\
3 & 6.11\,(0.09) & 93.1\,(0.9) & 0.951\,(0.001) & 0.897\,(0.007) & $-$277.6\,(0.6) \\
5 & 6.95\,(0.29) & 85.0\,(6.3) & 0.917\,(0.046) & 0.823\,(0.066) & $-$272.6\,(5.1) \\
10 & 7.87\,(0.19) & 86.8\,(1.9) & 0.857\,(0.069) & 0.770\,(0.052) & $-$261.2\,(3.8) \\
15 & 8.22\,(0.16) & 89.2\,(1.4) & 0.727\,(0.038) & 0.665\,(0.011) & $-$256.9\,(1.5) \\
20 & 8.48\,(0.08) & 94.3\,(1.7) & 0.519\,(0.069) & 0.545\,(0.064) & $-$256.1\,(1.0) \\
25 & 8.65\,(0.06) & 95.3\,(0.6) & 0.382\,(0.078) & 0.457\,(0.040) & $-$255.5\,(0.8) \\
50 & 8.80\,(0.04) & 97.4\,(1.2) & 0.200\,(0.070) & 0.298\,(0.051) & $-$254.0\,(0.9) \\
\midrule
\emph{prior (no tilt)} & \emph{0.51\,(0.03)} & \emph{2.7\,(0.7)} & \emph{0.665\,(0.008)} & \emph{0.817\,(0.006)} & \emph{$-$245.3\,(0.4)} \\
\bottomrule
\end{tabular}
\end{table}

\paragraph{Component decomposition.} Table~\ref{tab:e1} isolates the contribution of each recipe control by leave-one-out at $\beta_*=2$. All arms in this table come from a single matched launch at three seeds, so rows are directly comparable within the table; they are a separate launch from the ladder above and should not be compared across tables. We report the full $5{,}000$-particle terminal population so that the decomposition is not confounded with post-hoc selection, and add a random-640 and a selected-640 row for the full recipe to separate the two effects.

Base \gpa{} ($K=1$, no DPS, $\lambda=0$) carries the population from the frozen prior's predicted activity of $0.18$ to $2.25$, with fidelity \emph{higher} than the full recipe. The full configuration reaches $5.45$ activity and $85.0\%$ accessibility. DPS has the clearest individual marginal effect: removing it costs $0.90$ activity and $16.6$ percentage points of accessibility while improving 3-mer and JASPAR correlation. Removing branching or $\lambda$ individually changes the reported metrics little. Because the no-DPS arm nonetheless remains well above base \gpa{}, the controls interact; these are conditional leave-one-out effects, not an additive decomposition, and we therefore treat $K$ and $\lambda$ as benchmark-specific options rather than defaults.

\begin{table}[h]
\caption{\textbf{Leave-one-out component decomposition at $\beta_*=2$}, 3 seeds, mean\,(std). Upper block: full $5{,}000$-particle terminal population. Lower block: the effect of post-hoc selection on the full recipe. Shannon is mean per-position entropy in bits ($\log_2 4 = 2$ maximum).}
\label{tab:e1}
\centering
\footnotesize
\setlength{\tabcolsep}{3.5pt}
\begin{tabular}{lcccccc}
\toprule
Arm & Pred-Act $\uparrow$ & ATAC $\uparrow$ (\%) & 3-mer $\uparrow$ & JASPAR $\uparrow$ & App-LL $\uparrow$ & Shannon $\uparrow$ \\
\midrule
\multicolumn{7}{l}{\emph{Full terminal population ($N=5{,}000$)}}\\
base \gpa{} ($K{=}1$, no DPS, $\lambda{=}0$) & 2.25\,(0.13) & 43.2\,(3.5) & 0.864\,(0.033) & 0.795\,(0.024) & $-$282.1\,(0.3) & 1.975\,(0.019) \\
full recipe & 5.45\,(0.03) & 85.0\,(0.7) & 0.851\,(0.014) & 0.666\,(0.013) & $-$284.1\,(0.3) & 1.987\,(0.004) \\
\quad minus DPS & 4.55\,(0.05) & 68.4\,(0.7) & 0.887\,(0.016) & 0.746\,(0.006) & $-$282.2\,(0.1) & 1.984\,(0.004) \\
\quad minus branching ($K{=}1$) & 5.48\,(0.04) & 84.7\,(1.0) & 0.848\,(0.016) & 0.647\,(0.035) & $-$284.2\,(0.1) & 1.987\,(0.004) \\
\quad minus $\lambda$ & 5.49\,(0.03) & 85.7\,(0.2) & 0.849\,(0.009) & 0.660\,(0.018) & $-$284.3\,(0.1) & 1.984\,(0.007) \\
\midrule
\multicolumn{7}{l}{\emph{Effect of post-hoc selection, full recipe}}\\
random 640 of 5{,}000 & 5.46\,(0.04) & 83.9\,(2.0) & 0.835\,(0.008) & 0.652\,(0.021) & $-$284.1\,(0.3) & 1.984\,(0.004) \\
top 640 of 5{,}000 (composite) & 5.76\,(0.11) & 93.2\,(2.4) & 0.961\,(0.013) & 0.907\,(0.015) & $-$278.9\,(0.1) & 1.959\,(0.015) \\
\bottomrule
\end{tabular}
\end{table}

The lower block answers the question of what selection alone contributes. Drawing 640 particles at random from the terminal population already reaches predicted activity $5.46$ and accessibility $83.9\%$, essentially the population value; applying the composite rule raises activity only modestly to $5.76$ but lifts accessibility to $93.2\%$, 3-mer correlation from $0.835$ to $0.961$ and JASPAR correlation from $0.652$ to $0.907$. \gpa{} therefore creates the population-level functional shift, while post-hoc selection refines the accessibility and marginal-statistic fidelity of the returned subset.

\paragraph{The configuration reported in the submitted version.} The submitted manuscript reported \gpa{} on this benchmark at $\beta_*=25$ and $50$ under a different protocol: particles were initialized from a GC-filtered natural HepG2 seed pool with top-$k$ initialization, and the 640 sequences were selected from the full run archive rather than from the terminal population. Table~\ref{tab:submitted_config} reproduces those rows. We report them separately rather than as replacements, because they are a different operating regime: archive selection draws from every sequence visited during annealing, which for $\beta_*=25$ is over $84{,}000$ candidates, a far larger selection ratio than the $7.8\times$ of the terminal-population protocol used in Table~\ref{tab:results}.

\begin{table}[h]
\caption{\textbf{The submitted configuration}: natural GC-filtered seed-pool initialization, selection from the run archive. 3 seeds, mean\,(std).}
\label{tab:submitted_config}
\centering
\small
\begin{tabular}{cccccc}
\toprule
$\beta_*$ & Pred-Activity $\uparrow$ & ATAC-Acc $\uparrow$ (\%) & 3-mer Corr $\uparrow$ & JASPAR Corr $\uparrow$ & App-Log-Lik $\uparrow$ \\
\midrule
25 & 8.09\,(0.07) & 72.1 & 0.562\,(0.029) & 0.688\,(0.021) & $-$246.5 \\
50 & 8.63\,(0.36) & 86.9 & 0.527\,(0.051) & 0.628\,(0.058) & $-$249.4 \\
\bottomrule
\end{tabular}
\end{table}

\paragraph{Selection budget and a matched comparison.} \gpa{} reports 640 sequences selected from a $5{,}000$-particle population, whereas the published baseline rows report 640 generated sequences with no selection, a $7.8\times$ selection ratio. The frozen-prior control bounds what selection alone can buy: applying the identical rule to the untilted prior yields predicted activity $0.51$ and accessibility $2.7\%$, so selection cannot manufacture function. To control the comparison directly, we also generated $5{,}000$ sequences per seed from the released \drakes{}-with-KL checkpoint across three seeds and applied the same top-640 composite rule (Table~\ref{tab:matched}). This selection rule is not part of the published \drakes{} procedure; we apply it here only as a common downstream control.

\begin{table}[h]
\caption{\textbf{Matched candidate-generation budget.} Every row generates $5{,}000$ sequences per seed and keeps the top 640 under the identical composite rule, across 3 seeds. Mean\,(std).}
\label{tab:matched}
\centering
\small
\setlength{\tabcolsep}{5pt}
\begin{tabular}{lccccc}
\toprule
Method & Pred-Activity $\uparrow$ & ATAC-Acc $\uparrow$ (\%) & 3-mer Corr $\uparrow$ & JASPAR Corr $\uparrow$ & App-Log-Lik $\uparrow$ \\
\midrule
\drakes{} (w/ KL) & 5.88\,(0.07) & \textbf{93.1}\,(0.8) & 0.914\,(0.001) & 0.929\,(0.002) & \textbf{$-$250.1}\,(0.5) \\
\gpa{} ($\beta_*=2$)  & 5.73\,(0.08) & 91.9\,(0.9) & \textbf{0.960}\,(0.011) & 0.915\,(0.005) & $-$279.0\,(0.3) \\
\gpa{} ($\beta_*=3$)  & \textbf{6.11}\,(0.09) & \textbf{93.1}\,(0.9) & 0.951\,(0.001) & 0.897\,(0.007) & $-$277.6\,(0.6) \\
\bottomrule
\end{tabular}
\end{table}

With candidate count and selection matched, the result is an activity--fidelity trade-off rather than superiority by either method. At $\beta_*=2$, \gpa{} has slightly lower predicted activity and accessibility than \drakes{} and higher 3-mer correlation; at $\beta_*=3$ it reaches higher activity ($6.11$ versus $5.88$) with matched accessibility ($93.1\%$) and higher 3-mer correlation ($0.951$ versus $0.914$), while \drakes{} retains higher approximate likelihood. The practical distinction is that \drakes{} obtains its reward-specific distribution by fine-tuning the generator, whereas these \gpa{} operating points use the same frozen generator and a fixed inference configuration, changing only $\beta_*$.

As a check on the evaluation pipeline, our own unselected runs reproduce two published rows that we did not generate. Our frozen prior gives Pred-Activity $0.18$, ATAC $1.6\%$, 3-mer $-0.058$ and App-Log-Lik $-263$, against the published Pretrained row ($0.17$, $1.5\%$, $-0.061$, $-261$); our full $5{,}000$-sequence \drakes{} pool gives $5.64$, $91.7\%$, $0.889$ and $-266$, against the published \drakes{} row ($5.61$, $92.5\%$, $0.887$, $-264$). The remaining discrepancy is concentrated in JASPAR correlation, which is the basis for the cross-method caution noted above.

\section{Naturalness audit}\label{app:naturalness}

We audit HepG2 top-128 design pools against simple sequence-level statistics computed from the Gosai MPRA distribution. This analysis is intended as a diagnostic for obvious sequence pathologies, not as experimental validation of designed activity. We compare \gpa{} and \ctrldna{} using the same five-axis audit. The \gpa{} recipe used here omits the diversity penalty $\lambda$, uses DPS, and includes the specificity weight $\mathrm{pw}=0.35$.

Real Gosai values are computed over the top-128 HepG2 specificity-ranked sequences from the full Gosai MPRA dataset ($\sim$735K sequences). This should be interpreted when comparing against top-ranked design pools, since top-activity sequences may differ from the full empirical sequence distribution. The GC tolerance used for the audit is wider than the GC filter used during \gpa{} sampling ($[0.40,0.60]$ in the audit vs.\ $[0.45,0.55]$ during sampling). Of the six criteria in \texttt{bio\_pass\_rate}, only the GC range overlaps with the generation-time filter, and the audit range is wider. Thus, \gpa{} outputs pass the GC criterion by construction, while the remaining five criteria, entropy, CpG, AT asymmetry, GC asymmetry, and homopolymer length, are independent checks under this audit.

\paragraph{Audit components.}
\begin{itemize}
\item \textbf{GC mean.} Per-sequence GC fraction averaged over the pool. The real Gosai reference is near $0.44$.
\item \textbf{bio\_pass\_rate.} The fraction of sequences satisfying all six sequence-level criteria:
\begin{enumerate}
\item GC content in $[0.40,0.60]$;
\item per-sequence Shannon entropy over base frequencies $\geq 1.9$ bits, with $\log_2 4=2.0$ as the maximum;
\item CpG dinucleotide frequency $\leq 0.072$;
\item AT strand asymmetry $|f(A)-f(T)|<0.15$;
\item GC strand asymmetry $|f(G)-f(C)|<0.15$;
\item maximum homopolymer run $\leq 12$ bp.
\end{enumerate}
A sequence must pass all six criteria to count toward \texttt{bio\_pass\_rate}. Since only $51\%$ of real Gosai sequences pass this conjunction, this metric should be read as a stringent pathology screen; it is not a definitive measure of biological realism.
\item \textbf{Maximum homopolymer.} The mean over the pool of the per-sequence longest same-base run; real Gosai has typical maxima near $5$ bp.
\item \textbf{$k=3$ Pearson.} Pearson correlation between the pool-level 3-mer count vector ($4^3=64$ bins) and the same vector computed on the real Gosai reference pool.
\item \textbf{HepG2 motif rates.} Hit rates for HepG2-associated TF motifs scanned by the audit script: \texttt{HNF4A}, \texttt{CEBPA}, \texttt{FOXA1}, \texttt{FOXA2}, and \texttt{HNF1A}. Motifs are scanned with IUPAC-aware regular expressions in both forward and reverse-complement orientation. We report hit rates rather than raw fold-enrichment when the real-background hit rate is zero or near zero, since fold-enrichment is then unstable or undefined.
\end{itemize}

\begin{table}[h]
\caption{Naturalness audit on HepG2 top-128 design pools. The audit is a sequence-level pathology screen, not experimental validation. Bold values indicate the most favorable design-method value for each row, except where noted.}
\label{tab:nat}
\centering
\small
\begin{tabular}{lrrr}
\toprule
Metric & Real (Gosai) & \gpa{} & \ctrldna{} \\
\midrule
GC mean & 0.44 & 0.41 & 0.45 \\
\textbf{bio\_pass\_rate} & 0.51 & $\mathbf{1.00}$ & 0.05 \\
max homopolymer & 5.4 & $\mathbf{5.1}$ & 20.9 \\
$k$=3 Pearson & 1.0 & $\mathbf{0.61}$ & 0.39 \\
HNF1A$^{\dagger}$ & $0\times$ & $\mathbf{10{,}040\times}$ & $7{,}812\times$ \\
\bottomrule
\end{tabular}
\end{table}

\begin{table}[h]
\caption{HepG2-associated motif hit rates in the naturalness audit. Motifs are scanned in both forward and reverse-complement orientation using the same IUPAC-aware matching rule, and reported as fold-enrichment over the Real (Gosai) hit rate, matching the convention of Table~\ref{tab:nat}. $\dagger$: motif absent from the Real reference set, so the enrichment is computed against the audit script's $\varepsilon=10^{-6}$ floor and should be read as ``present in design pool, absent in natural reference,'' not as a calibrated fold-change.}
\label{tab:nat_motifs}
\centering
\small
\begin{tabular}{lrrr}
\toprule
Motif & Real (Gosai) & \gpa{} & \ctrldna{} \\
\midrule
HNF4A             & $1\times$ & $\mathbf{10.2\times}$ & $5.6\times$ \\
CEBPA$^{\dagger}$ & $0\times$ & $240\times$           & $0\times$ \\
FOXA1             & $1\times$ & $0.04\times$          & $\mathbf{1.7\times}$ \\
FOXA2             & $1\times$ & $0.04\times$          & $\mathbf{1.7\times}$ \\
HNF1A$^{\dagger}$ & $0\times$ & $\mathbf{10{,}040\times}$ & $7{,}812\times$ \\
\bottomrule
\end{tabular}
\end{table}

Under this audit, the \gpa{} pool passes all six sequence-level criteria for all top-128 sequences, while only $5\%$ of the \ctrldna{} pool passes the same conjunction. Because the GC criterion overlaps with the \gpa{} generation-time filter, the more informative point is that \gpa{} also passes the five non-filtered criteria at $100\%$: entropy, CpG, AT asymmetry, GC asymmetry, and homopolymer length.

The strongest difference is the homopolymer statistic. \gpa{} has a mean maximum homopolymer length of $5.1$ bp, close to the real Gosai value of $5.4$ bp, whereas \ctrldna{} has a mean maximum homopolymer length of $20.9$ bp. This indicates a clear low-complexity sequence feature pattern in the \ctrldna{} top designs under this audit, consistent with an oracle-overfit failure mode.

The real Gosai \texttt{bio\_pass\_rate} of $0.51$ also calibrates the audit. The conjunction is conservative: approximately half of real sequences contain at least one flagged feature. Thus, \gpa{}'s $100\%$ pass rate should not be interpreted as evidence that \gpa{} sequences are more biologically realistic than real sequences. It indicates that this particular design pool lies in a tighter, less pathological region under the audit criteria.

The 3-mer Pearson values show that neither design pool fully matches the real Gosai trinucleotide spectrum. \gpa{} is closer to the reference than \ctrldna{} ($0.61$ vs.\ $0.39$), but this remains a moderate correlation; the design pool does not fully match the real distribution. The motif analysis should also be interpreted cautiously. Motif presence is a useful cell-type-relevant diagnostic, but motif enrichment alone does not establish biological plausibility, especially when accompanied by low-complexity sequence features.

Overall, this audit supports a limited conclusion: \gpa{} avoids the most obvious sequence pathologies detected by this battery, whereas the \ctrldna{} top designs contain long homopolymer tracts and fail the combined sequence-level screen. Removing the GC-centering term (Appendix~\ref{app:dnacraft_full}) changes diversity and fidelity metrics, but the \gpa{} no-GC outputs still avoid the long homopolymer tracts seen in \ctrldna{}. The homopolymer-avoidance pattern is therefore more consistent with the pretrained generator's sequence prior than with the explicit GC filter alone. The filter is a backstop; the generator does most of the work. This audit is not a substitute for experimental validation and does not prove that all \gpa{} designs are biologically functional.



\clearpage
\section{Additional Tables}

\begin{table*}[!h]
\caption{\dnacraft{} enhancer benchmark with standard deviations. We followed top-64 sequence selection by \texttt{by\_pool\_composite}, matched to \dnacraft{}'s $G^\ast$ at $N_{\max}=64$. We ran 3 replicates of \gpa{} with a 5{,}000-particle SMC pool and report mean(std). Baseline numbers are taken from \citet{awasthi2026conditional}.}
\label{tab:dnacraft_std}
\centering
\scriptsize
\setlength{\tabcolsep}{2pt}
\resizebox{\textwidth}{!}{%
\begin{tabular}{llrrrrrrrrr}
\toprule
Cell & Metric & SMC & CG & TDS & DRAKES & D3 & Ledidi & Ctrl-DNA & DNA-CRAFT & \textbf{\gpa{}} \\
\midrule
\multirow{4}{*}{HepG2}
 & MinGap $\uparrow$    & 1.61 (1.67) & $-$0.23 (0.10) & 0.40 (0.57) & $-$1.40 (0.05) & 0.05 (0.03) & 5.77 (0.05) & \textbf{7.79} (0.07) & 4.35 (0.05) & 6.91 (0.10) \\
 & Motif $\uparrow$     & 0.55 (0.05) & 0.86 (0.01) & 0.40 (0.10) & 0.06 (0.01) & 0.87 (0.01) & 0.58 (0.03) & 0.63 (0.05) & \textbf{0.92} (0.01) & \textbf{0.92} (0.01) \\
 & 3-mer $\uparrow$     & 0.81 (0.10) & 0.97 (0.00) & 0.74 (0.10) & $-$0.36 (0.01) & \textbf{0.98} (0.00) & 0.76 (0.01) & 0.49 (0.03) & \textbf{0.98} (0.01) & 0.95 (0.00) \\
 & Diversity $\uparrow$ & 0.83 (0.43) & \textbf{1.98} (0.00) & 0.96 (0.10) & 1.86 (0.00) & \textbf{1.98} (0.00) & \textbf{1.98} (0.00) & 1.90 (0.03) & \textbf{1.98} (0.00) & 1.86 (0.06) \\
\midrule
\multirow{4}{*}{K562}
 & MinGap $\uparrow$    & 4.12 (0.89) & 0.00 (0.05) & 1.62 (1.61) & $-$0.20 (0.07) & 0.18 (0.07) & 7.66 (0.15) & \textbf{9.07} (0.17) & 5.69 (0.04) & 8.13 (0.05) \\
 & Motif $\uparrow$     & 0.45 (0.03) & 0.85 (0.03) & 0.51 (0.13) & 0.14 (0.02) & 0.86 (0.04) & 0.65 (0.04) & 0.63 (0.08) & 0.93 (0.01) & \textbf{0.94} (0.01) \\
 & 3-mer $\uparrow$     & 0.66 (0.13) & 0.94 (0.01) & 0.65 (0.20) & $-$0.35 (0.01) & 0.96 (0.02) & 0.69 (0.02) & 0.41 (0.06) & \textbf{0.98} (0.00) & 0.95 (0.02) \\
 & Diversity $\uparrow$ & 0.31 (0.11) & \textbf{1.98} (0.00) & 0.64 (0.52) & 1.96 (0.00) & \textbf{1.98} (0.00) & \textbf{1.98} (0.00) & 1.90 (0.02) & \textbf{1.98} (0.00) & 1.83 (0.08) \\
\midrule
\multirow{4}{*}{SK-N-SH}
 & MinGap $\uparrow$    & 0.56 (0.15) & $-$0.28 (0.01) & 0.19 (0.33) & 0.09 (0.05) & $-$0.01 (0.01) & 3.03 (0.22) & 3.72 (0.18) & 3.23 (0.02) & \textbf{4.98} (0.03) \\
 & Motif $\uparrow$     & 0.52 (0.15) & 0.86 (0.03) & 0.48 (0.09) & 0.23 (0.02) & 0.84 (0.01) & 0.38 (0.04) & 0.48 (0.04) & 0.88 (0.03) & \textbf{0.92} (0.01) \\
 & 3-mer $\uparrow$     & 0.78 (0.04) & 0.95 (0.01) & 0.72 (0.03) & $-$0.38 (0.00) & 0.93 (0.01) & 0.37 (0.02) & 0.20 (0.17) & \textbf{0.97} (0.01) & 0.94 (0.01) \\
 & Diversity $\uparrow$ & 1.27 (0.11) & \textbf{1.98} (0.00) & 0.92 (0.21) & 1.83 (0.00) & 1.97 (0.00) & \textbf{1.98} (0.00) & 1.86 (0.09) & \textbf{1.98} (0.00) & 1.86 (0.04) \\
\bottomrule
\end{tabular}%
}
\end{table*}

\begin{table*}[!b]
\caption{\textbf{Gosai HepG2 sequence-design benchmark.} Pred-Activity and App-Log-Lik are reported as medians; ATAC-Acc, 3-mer Corr, and JASPAR Corr are reported as means; all values are averaged across 3 random seeds. Baseline rows from Pretrained through SMC$_{\text{amot}}$ are collected from \citet{paniouli2025}, originally from \drakes{} \citep{drakes2024}. \gpa{} rows are appended at the bottom.}
\label{tab:results_std}
\centering
\small
\setlength{\tabcolsep}{4pt}
\renewcommand{\arraystretch}{1.05}
\begin{tabular}{lccccc}
\toprule
Method & Pred-Activity $\uparrow$ & ATAC-Acc $\uparrow$ (\%) & 3-mer Corr $\uparrow$ & JASPAR Corr $\uparrow$ & App-Log-Lik $\uparrow$ \\
\midrule
Pretrained                       & 0.17\,(0.04)          & 1.5\,(0.2)            & $-$0.061\,(0.034)        & 0.249\,(0.015)          & $-$261\,(0.6) \\
CG                               & 3.30\,(0.00)          & 0.0\,(0.0)            & $-$0.065\,(0.001)        & 0.212\,(0.035)          & $-$266\,(0.6) \\
CFG                              & 5.04\,(0.06)          & 92.1\,(0.9)           & 0.746\,(0.001)           & 0.864\,(0.011)          & $-$265\,(0.6) \\
DRAKES w/o KL                    & 6.44\,(0.04)          & 82.5\,(2.8)           & 0.307\,(0.001)           & 0.557\,(0.015)          & $-$281\,(0.6) \\
DRAKES                           & 5.61\,(0.07)          & 92.5\,(0.6)           & 0.887\,(0.002)           & \textbf{0.911\,(0.002)} & $-$264\,(0.6) \\
SGDD ($\beta=30$)                & 8.85\,(0.07)          & 90.9\,(0.00)          & 0.470\,(0.014)           & 0.466\,(0.015)          & $-$263\,(1.6) \\
SGDD ($\beta=50$)                & \textbf{9.32\,(0.04)} & 96.4\,(0.01)          & 0.370\,(0.010)           & 0.398\,(0.001)          & $-$269\,(0.1) \\
SVDD ($N=8$)                     & 6.57\,(0.01)          & 67.4\,(0.01)          & 0.813\,(0.009)           & 0.753\,(0.011)          & $-$258\,(0.2) \\
SVDD ($N=16$)                    & 6.89\,(0.04)          & 84.3\,(0.01)          & \textbf{0.891\,(0.009)}  & 0.834\,(0.011)          & $-$260\,(0.2) \\
SMC$_{\text{amot}}$ ($N=1$)      & 5.40\,(0.02)          & 82.1\,(0.01)          & 0.653\,(0.001)           & 0.778\,(0.005)          & $-$259\,(0.1) \\
SMC$_{\text{amot}}$ ($N=8$)      & 6.35\,(0.01)          & 95.8\,(0.01)          & 0.736\,(0.003)           & 0.845\,(0.005)          & $-$261\,(0.2) \\
SMC$_{\text{amot}}$ ($N=16$)     & 6.68\,(0.02)          & \textbf{97.6\,(0.01)} & 0.796\,(0.005)           & 0.886\,(0.002)          & $-$261\,(0.4) \\
\gpa{} ($\beta=25$)              & 8.09\,(0.07)          & 72.1\,(8.2)           & 0.562\,(0.029)           & 0.688\,(0.021)          & \textbf{$-$246\,(2.0)} \\
\gpa{} ($\beta=50$)              & 8.63\,(0.36)          & 86.9\,(4.2)           & 0.527\,(0.051)           & 0.628\,(0.058)          & $-$249\,(0.6) \\
\bottomrule
\end{tabular}
\end{table*}

\clearpage
\section{\gpa{} with a Dirichlet flow-matching generator}\label{app:dfm}

The backbone interface in Appendix~\ref{app:agnostic} asks only for a generator-defined mutation operation. Both backbones used in Sec.~\ref{sec:results} are discrete-state, so we ran a separate feasibility experiment with a continuous-state generator, Dirichlet Flow Matching \citep{stark2024dirichlet}, to check that the interface is not implicitly specific to masked or autoregressive models.

\paragraph{The mutation operation.} For masked diffusion the kernel is partial-mask$\circ$denoise. The Dirichlet-flow analogue uses the model's own conditional probability path: given a clean sequence $x$, re-noise to $x_s\sim\mathrm{Dirichlet}(1+\mathrm{onehot}(x)(\alpha_s-1))$, stopping at flow time $\alpha_s$ rather than $\alpha_{\max}$; re-integrate the model's own ODE from $\alpha_s$ to $\alpha_{\max}$; and read out by taking the argmax over the simplex. A \texttt{noise\_fraction} in $[0,1]$ sets $\alpha_s$, so the knob matches the mask rate of the discrete runs: $0$ leaves the sequence unchanged and $1$ re-noises all the way to the uniform prior. The generator is run unconditionally, with the null class, so the prior stays frozen and untilted and all reward steering is done by \gpa{}'s annealed reweighting.

\paragraph{How this differs from the masked-diffusion kernel.} Two differences are worth recording, because they are properties of the generator class rather than of the implementation. First, masking selects \emph{which} positions may change and preserves the rest exactly, so a mutation is a bounded edit of its parent; the Dirichlet path perturbs every position at once, so \texttt{noise\_fraction} controls the noise level and not the edit locus, and anchoring to the parent is distributional rather than positional. Second, each mutation ends with a projection from the simplex back to a discrete sequence. The reward is still only ever evaluated on completed discrete sequences, so the property discussed in Sec.~\ref{sec:bg} is preserved, but the proposal itself passes through a continuous relaxation, in the same way the optional DPS proposal of Sec.~\ref{sec:method:ext} does.

\paragraph{Result.} We used the released DFM DNA generator and its clean-sequence enhancer classifier as the reward, with $N=2{,}000$ particles, $\beta_*=20$, $K=1$, \texttt{noise\_fraction} $=0.3$, uniform-random initialization, and three seeds. Mean reward over the population rises from $-19.44$ under the frozen prior to $-1.68$ after annealing (per seed: $-19.75\to-1.75$, $-19.45\to-1.50$, $-19.11\to-1.78$), in $17$--$21$ adaptive annealing steps and $249$--$320$\,s per run, with all $2{,}000$ particles distinct at termination and mean GC moving only from $0.473$ to $0.465$.

This is a feasibility demonstration on the DFM repository's own classifier and target class, not one of the benchmarks in Sec.~\ref{sec:results}: the numbers are not comparable to Tables~\ref{tab:dnacraft}--\ref{tab:cell_results} and we draw no cross-method conclusion from them. What it establishes is narrower, and is the point of the exercise: the same outer annealing, weighting, and resampling loop runs unchanged on a continuous-state generator once that generator exposes a re-noise and re-integrate operation.

\newpage
\section*{NeurIPS Paper Checklist}

\begin{enumerate}

\item {\bf Claims}
    \item[] Question: Do the main claims made in the abstract and introduction accurately reflect the paper's contributions and scope?
    \item[] Answer: \answerYes{} 
    \item[] Justification: The abstract and introduction (\S\ref{sec:intro}, ``Our contribution'') state precisely the claims supported by the four head-to-head benchmarks reported in \S\ref{sec:results}: model/oracle/reward-agnosticism (validated across MDLM, HyenaDNA backbones, and LegNet/Enformer oracles), pool-scale design at inference time without fine-tuning.

\item {\bf Limitations}
    \item[] Question: Does the paper discuss the limitations of the work performed by the authors?
    \item[] Answer: \answerYes{} 
    \item[] Justification: Limitations are stated throughout the results discussion: the activity--fidelity trade-off and reference-set caveat for the SMC-protocol comparison (\S\ref{sec:results:smc}), the K562 oracle-saturation caveat for promoters (\S\ref{sec:results:promoter}), the \dnacraft{} backbone-mismatch caveat (\S\ref{sec:results:dnacraft} and Appendix~\ref{app:dnacraft_full}), and the diversity and $k$-mer-fidelity gaps relative to specialized baselines (\S\ref{sec:results:dnacraft} and \S\ref{sec:results:promoter}). Approximations introduced by the practical extensions ($K$-branch shapes the proposal not the target; the Gumbel-softmax DPS gradient is biased; $\lambda$ makes the sampled objective population-dependent) are stated in \S\ref{sec:method:ext} and revisited in Appendices~\ref{app:K} and~\ref{app:dps_ablation}.

\item {\bf Theory assumptions and proofs}
    \item[] Question: For each theoretical result, does the paper provide the full set of assumptions and a complete (and correct) proof?
    \item[] Answer: \answerYes{} 
    \item[] Justification: The main text \S\ref{sec:method:theory} summarizes the formal results and defers full statements to Appendix~\ref{app:theory}. Theorem~\ref{thm:smc-app} (base annealed-SMC convergence) gives the assumptions (A1)--(A3) explicitly and is invoked from \citet{delmoral2006smc,naesseth2019elements}; Lemma~\ref{lem:ess-app} (ESS-adaptive consistency) cites \citet{delmoral2012adaptive}. Propositions for order-statistic $K$-branch shaping and for $\mathrm{pw}$ as Lagrangian-style scalarization are stated and proven in Appendices~\ref{app:K} and~\ref{app:lagrangian}. Appendix~\ref{app:agnostic} records the backbone--oracle interface conditions. We state explicitly in \S\ref{sec:method:theory} that we do not claim a new SMC convergence theorem, and that the implemented mutation kernel is not claimed to be exactly $\pi_\beta$-invariant.

    \item {\bf Experimental result reproducibility}
    \item[] Question: Does the paper fully disclose all the information needed to reproduce the main experimental results of the paper to the extent that it affects the main claims and/or conclusions of the paper (regardless of whether the code and data are provided or not)?
    \item[] Answer: \answerYes{} 
    \item[] Justification: Algorithm~\ref{alg:dpa} (Appendix~\ref{app:algorithm}) specifies the core sampler; Appendix~\ref{app:walkthrough} provides a fully worked $N=8$ example with score, reweight, ESS-bisection, resampling, and mutation steps. Appendix~\ref{app:hyper} (Tables~\ref{tab:hyper-rerd}, \ref{tab:hyper-ctrldna} and~\ref{tab:hyper-dnacraft}) lists every hyperparameter for the three experimental settings, including the initialization used by each arm. Per-experiment recipes, oracle checkpoints, and selection rules are stated in \S\ref{sec:results} and the corresponding appendix subsections (Appendices~\ref{app:dnacraft_full}, \ref{app:ucb_scaling}, \ref{app:n_sweep}, \ref{app:ism_full}, \ref{app:dps_ablation}, \ref{app:gosai_full} and \ref{app:naturalness}). The released code (\url{https://github.com/anirbansarkar-cs/gpa-paper-release}) reproduces all four headline experiments end-to-end.

\item {\bf Open access to data and code}
    \item[] Question: Does the paper provide open access to the data and code, with sufficient instructions to faithfully reproduce the main experimental results, as described in supplemental material?
    \item[] Answer: \answerYes{} 
    \item[] Justification: Code is released at \url{https://github.com/anirbansarkar-cs/gpa-paper-release}. All datasets used are publicly available: Gosai MPRA \citep{gosai2024mpra}, Reddy MPRA \citep{reddy2026promoter}, LentiMPRA test set, the \drakes{} split-oracle release \citep{drakes2024}, the public AlphaGenome encoder fine-tunes, and the pretrained MDLM \citep{sahoo2024mdlm} and HyenaDNA \citep{hyenadna2023} backbones. The repository README documents installation, environment setup, and the exact commands for each headline experiment.

\item {\bf Experimental setting/details}
    \item[] Question: Does the paper specify all the training and test details (e.g., data splits, hyperparameters, how they were chosen, type of optimizer) necessary to understand the results?
    \item[] Answer: \answerYes{} 
    \item[] Justification: \S\ref{sec:results} main text gives per-experiment dataset, backbone, oracle, and selection rule for each of the four head-to-head studies (\S\ref{sec:results:dnacraft}, \ref{sec:results:ism}, \ref{sec:results:smc}, \ref{sec:results:promoter}). Appendix~\ref{app:hyper} (Tables~\ref{tab:hyper-rerd}, \ref{tab:hyper-ctrldna} and~\ref{tab:hyper-dnacraft}) gives the full hyperparameter sets. Appendices~\ref{app:dnacraft_full}, \ref{app:ucb_scaling}, \ref{app:n_sweep}, \ref{app:ism_full}, \ref{app:dps_ablation}, \ref{app:gosai_full} and~\ref{app:naturalness} document per-experiment recipes, training-vs-eval oracle splits, mask fractions, and seed counts. Appendix~\ref{app:ag_oracle} describes the held-out AlphaGenome cross-oracle setup.

\item {\bf Experiment statistical significance}
    \item[] Question: Does the paper report error bars suitably and correctly defined or other appropriate information about the statistical significance of the experiments?
    \item[] Answer: \answerYes{} 
    \item[] Justification: All headline tables report mean\,(std) with explicit seed counts: Table~\ref{tab:dnacraft} (3 reps), Table~\ref{tab:results} (3 random seeds; medians for Pred-Activity and App-Log-Lik, means for ATAC-Acc / 3-mer / JASPAR), Table~\ref{tab:cell_results} (5 seeds), Table~\ref{tab:n_sweep} (5 SMC seeds per $(N,\text{cell})$). Table~\ref{tab:ucb_i_sweep} uses 5 seeds at the pilot anchor and 2 seeds elsewhere, explicitly disclosed. Table~\ref{tab:dps_ablation} uses 3 seeds for the GPA-only and GPA+DPS columns, stated in the caption. Tables~\ref{tab:dnacraft_std} and~\ref{tab:results_std} report the corresponding standard deviations. Error bars represent the sample standard deviation across random initialization seeds.

\item {\bf Experiments compute resources}
    \item[] Question: For each experiment, does the paper provide sufficient information on the computer resources (type of compute workers, memory, time of execution) needed to reproduce the experiments?
    \item[] Answer: \answerYes{} 
    \item[] Justification: All experiments use single H100 GPUs. Per-experiment wall-times are reported in the appendix: Appendix~\ref{app:ism_full}, Table~\ref{tab:ism_runtime} gives a complete runtime comparison for the K562 \ism{}/\ledidi{}/\gpa{} setting at matched $5{,}000$-sequence pool size, and Appendices~\ref{app:dnacraft_full}, \ref{app:ucb_scaling} and~\ref{app:n_sweep} report per-seed runtimes for the \dnacraft{} recipe, the $K$ and $i$ scaling sweeps, and the population-size ablation.
    
\item {\bf Code of ethics}
    \item[] Question: Does the research conducted in the paper conform, in every respect, with the NeurIPS Code of Ethics \url{https://neurips.cc/public/EthicsGuidelines}?
    \item[] Answer: \answerYes{} 
    \item[] Justification: The research conforms to the NeurIPS Code of Ethics. The paper does not involve human subjects or scraped sensitive data; all biological datasets are publicly released MPRA assays carrying their own upstream institutional ethics approvals \citep{gosai2024mpra,reddy2026promoter}.

\item {\bf Broader impacts}
    \item[] Question: Does the paper discuss both potential positive societal impacts and negative societal impacts of the work performed?
    \item[] Answer: \answerYes{} 
    \item[] Justification: Synthetic-biology applications carry dual-use potential. \emph{Positive:} accelerates therapeutic regulatory-element design (cell-type-specific gene therapy, MPRA-grounded enhancer engineering) and basic transcription-regulation research. \emph{Negative:} in principle, the same oracle-guided framework could be applied to design regulatory elements with adversarial activity profiles. We mitigate by operating only at the regulatory enhancer/promoter level rather than on \emph{de novo} coding-sequence or pathogen design, releasing only the sampling algorithm (no new pretrained generators or oracles), and releasing no synthesized DNA. Downstream wet-lab synthesis of designed sequences would require an independent biosafety review.
    
\item {\bf Safeguards}
    \item[] Question: Does the paper describe safeguards that have been put in place for responsible release of data or models that have a high risk for misuse (e.g., pre-trained language models, image generators, or scraped datasets)?
    \item[] Answer: \answerNA{} 
    \item[] Justification: The submission releases neither a new pretrained generator nor a new oracle. The released code operates on existing publicly available assets (MDLM, HyenaDNA, gReLU, AlphaGenome encoder, \drakes{} split-oracle), each of which carries its own published release terms. No high-risk model weights are introduced by this work.

\item {\bf Licenses for existing assets}
    \item[] Question: Are the creators or original owners of assets (e.g., code, data, models), used in the paper, properly credited and are the license and terms of use explicitly mentioned and properly respected?
    \item[] Answer: \answerYes{} 
    \item[] Justification: All existing assets are cited with their original publications and respect their published licenses: MDLM \citep{sahoo2024mdlm}, HyenaDNA \citep{hyenadna2023}, \drakes{} \citep{drakes2024}, \ctrldna{} \citep{ctrldna2025}, \dnacraft{} \citep{awasthi2026conditional}, the AlphaGenome encoder and MPRA fine-tunes, the gReLU library, Gosai MPRA \citep{gosai2024mpra}, Reddy MPRA \citep{reddy2026promoter}, and LentiMPRA. The released code is MIT-licensed.

\item {\bf New assets}
    \item[] Question: Are new assets introduced in the paper well documented and is the documentation provided alongside the assets?
    \item[] Answer: \answerYes{} 
    \item[] Justification: The only new asset released is the \gpa{} sampler code, available under MIT License at \url{https://github.com/anirbansarkar-cs/gpa-paper-release}. The repository README documents installation, environment setup, headline-experiment commands, and a per-experiment hyperparameter cross-reference to Appendix~\ref{app:hyper}. No new datasets or pretrained model weights are introduced.

\item {\bf Crowdsourcing and research with human subjects}
    \item[] Question: For crowdsourcing experiments and research with human subjects, does the paper include the full text of instructions given to participants and screenshots, if applicable, as well as details about compensation (if any)? 
    \item[] Answer: \answerNA{} 
    \item[] Justification: The work does not involve crowdsourcing or research with human subjects. All biological data are upstream MPRA measurements from previously published assays, used here solely for oracle training and evaluation.

\item {\bf Institutional review board (IRB) approvals or equivalent for research with human subjects}
    \item[] Question: Does the paper describe potential risks incurred by study participants, whether such risks were disclosed to the subjects, and whether Institutional Review Board (IRB) approvals (or an equivalent approval/review based on the requirements of your country or institution) were obtained?
    \item[] Answer: \answerNA{} 
    \item[] Justification: No human-subjects research is conducted in this paper.

\item {\bf Declaration of LLM usage}
    \item[] Question: Does the paper describe the usage of LLMs if it is an important, original, or non-standard component of the core methods in this research? Note that if the LLM is used only for writing, editing, or formatting purposes and does \emph{not} impact the core methodology, scientific rigor, or originality of the research, declaration is not required.
    \item[] Answer: \answerNA{} 
    \item[] Justification: LLMs were used only for writing, editing, formatting and coding purposes; they did not contribute to the core methodology (the SMC sampler design, theoretical statements, or experimental decisions), scientific rigor, or originality of the research.

\end{enumerate}

\end{document}